\documentclass[pdflatex,sn-nature]{sn-jnl}

\usepackage{graphicx}%
\usepackage{multirow}%
\usepackage{amsmath,amssymb,amsfonts}%
\usepackage{amsthm}%
\usepackage{mathrsfs}%
\usepackage[title]{appendix}%
\usepackage{xcolor}%
\usepackage{textcomp}%
\usepackage{manyfoot}%
\usepackage{booktabs}%
\usepackage{algorithm}%
\usepackage{algorithmicx}%
\usepackage{algpseudocode}%
\usepackage{listings}%
\usepackage{bm}
\usepackage{placeins}
\usepackage[mathlines]{lineno}
\newgeometry{
  left=1in,
  right=1in,
  top=1in,
  bottom=1in,
  bindingoffset=0pt,
  twoside=false
}
\renewcommand{\normalsize}{%
  \fontsize{11pt}{13.6pt}\selectfont
}
\renewcommand{\abstractfont}{%
  \normalfont\fontsize{11pt}{13.6pt}\selectfont
  \leftskip=24pt\rightskip=24pt\parfillskip=0pt plus 1fil}
\renewcommand{\abstractheadfont}{%
  \normalfont\fontsize{11pt}{13.6pt}\bfseries\selectfont\titraggedcenter}
\renewcommand{\keywordfont}{%
  \normalfont\fontsize{11pt}{13.6pt}\selectfont
  \leftskip=24pt\rightskip=24pt plus0.5fill}

\theoremstyle{thmstyleone}%
\newtheorem{theorem}{Theorem}
\newtheorem{proposition}[theorem]{Proposition}%

\theoremstyle{thmstyletwo}%

\theoremstyle{thmstylethree}%

\begin{document}

\title[Learning PDE evolution laws from few trajectories with a decoupled neural operator]{Learning PDE evolution laws from few trajectories with a decoupled neural operator}

\author[1]{\fnm{Huiyu} \sur{Yang}}\email{yanghy2024@mail.sustech.edu.cn}\equalcont{These authors contributed equally to this work.}
\author[2]{\fnm{Zhongxin} \sur{Yang}}\email{zhongxinyang@stu.pku.edu.cn}\equalcont{These authors contributed equally to this work.}
\author*[3]{\fnm{Yuntian} \sur{Chen}}\email{ychen@eitech.edu.cn}
\author*[1]{\fnm{Jianchun} \sur{Wang}}\email{wangjc@sustech.edu.cn}

\affil[1]{\orgdiv{Shenzhen Key Laboratory of Complex Aerospace Flows, Department of Mechanics and Aerospace Engineering}, \orgname{Southern University of Science and Technology}, \orgaddress{\city{Shenzhen}, \postcode{518055}, \country{China}}}

\affil[2]{\orgdiv{College of Engineering}, \orgname{Peking University}, \orgaddress{\city{Beijing}, \postcode{100871}, \country{China}}}

\affil[3]{\orgdiv{Ningbo Key Laboratory of Advanced Manufacturing Simulation}, \orgname{Eastern Institute of Technology}, \orgaddress{\city{Ningbo}, \postcode{315200}, \country{China}}}

\abstract{Neural operators provide fast surrogates for partial differential equation (PDE) simulations, but they typically need large amounts of simulation data and degrade sharply when the initial state departs from the training distribution, suggesting that they fit trajectories rather than learn the underlying evolution law. Here we introduce the decoupled neural operator (DNO), whose layers separate linear spatial operators, with kernels generated by coordinate networks, from a pointwise nonlinear map. This design provides a structural prior for learning PDE dynamics while preserving the capacity to represent complex nonlinear interactions. We evaluate DNO on progressively more complex fluid flows, up to three-dimensional turbulence, from initial states increasingly far from the training data. In three-dimensional Rayleigh–Taylor turbulence, training on a single trajectory yields accurate long-term predictions for initial perturbations whose characteristic scales span more than an order of magnitude. We find that DNO exhibits markedly higher data efficiency and out-of-distribution generalization than leading neural operators.}




\maketitle

Partial differential equations (PDEs) govern complex spatiotemporal processes in fluid dynamics, climate science, materials science and multiphysics systems~\cite{brunton2020machine,reichstein2019deep,butler2018machine}. Obtaining high-fidelity solutions, however, often requires fine spatial discretization, iterative temporal integration and substantial computational resources, which limits applications that require repeated simulation or rapid prediction~\cite{kochkov2021machine,vinuesa2022enhancing,lam2023learning}. Neural operators offer an alternative by learning nonlinear mappings between function spaces and approximating PDE solution operators directly from data~\cite{karniadakis2021physics,azizzadenesheli2024neural,kovachki2023neural}. Representative architectures include the Deep Operator Network (DeepONet)~\cite{lu2021learning} and the Fourier Neural Operator (FNO)~\cite{li2021fourier}. Subsequent developments have improved scalability, representation capacity and geometric adaptability through spectral methods~\cite{guibas2022afno,rahman2023uno,tran2023factorized,bonev2023spherical,george2024ifno}, transformer architectures~\cite{cao2021transformer,li2023oformer,hao2023gnot,li2023factformer,alkin2024upt} and geometry-aware formulations~\cite{pfaff2021learning,li2023gino,wu2024transolver,yang2026sato}. Nevertheless, two limitations persist. First, training a neural operator generally requires a large number of simulated trajectories. Second, predictive accuracy can decline significantly when inputs, such as initial conditions, fall outside the training distribution~\cite{lu2022comprehensive,subramanian2023towards}. These two limitations prevent neural operators from replacing numerical solvers in practical design optimization and control.

\begin{figure}[!t]
  \centering
  \includegraphics[width=\textwidth]{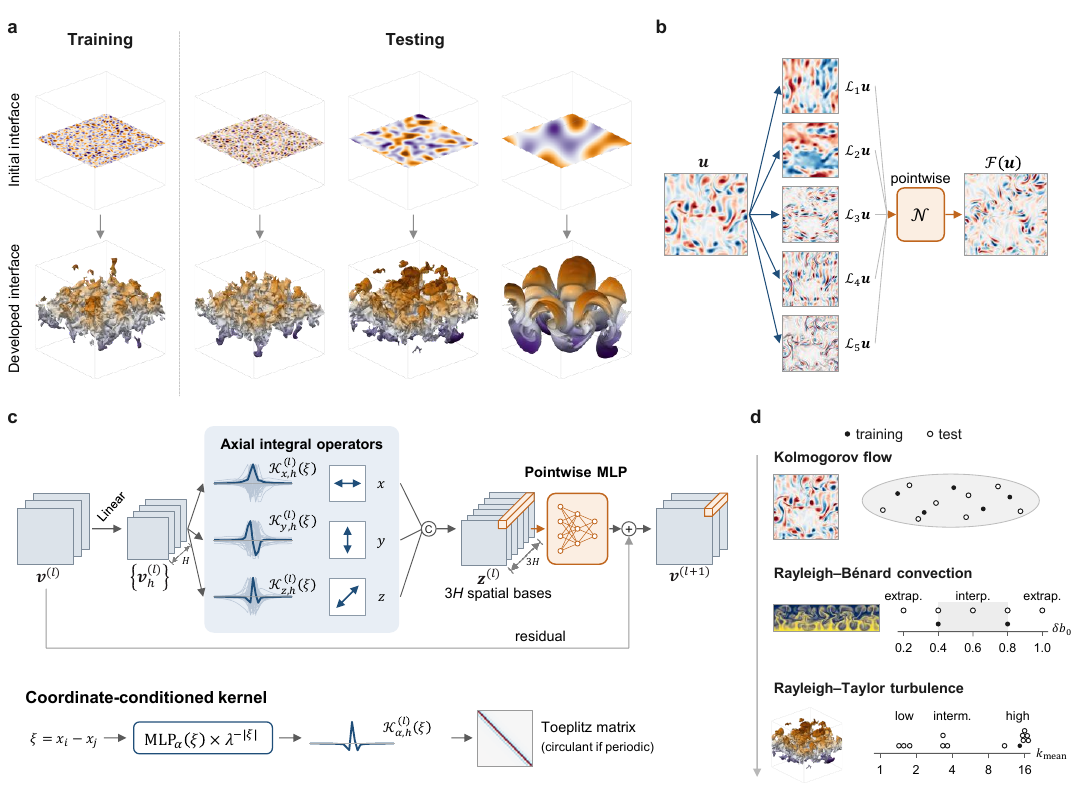}
  \caption{\textbf{Learning PDE evolution laws from few trajectories with the decoupled neural operator (DNO).}
  \textbf{a}, Generalization across initial conditions tests whether a model trained on trajectories from a few initial states can predict the structures that develop from unseen initial states and are absent from the training data.
  \textbf{b}, A nonlinear operator $\mathcal{F}$ acting on the state $\bm u$ is approximated by linear spatial operators $\mathcal{L}_k$, which map $\bm u$ to spatial bases of different scales and orientations, followed by a pointwise nonlinear map $\mathcal{N}$ that combines their values at each spatial point.
  \textbf{c}, In each DNO layer, axial integral operators with coordinate-conditioned kernels generate spatial bases, and a pointwise MLP maps them to a residual update.
  \textbf{d}, Three benchmarks are ordered by increasing distribution shift between training and test initial conditions, from Kolmogorov flow (in distribution) to Rayleigh–B\'{e}nard convection (shift in initial buoyancy amplitude $\delta b_0$) and Rayleigh–Taylor turbulence (shift in initial perturbation spectrum, measured by $k_{\mathrm{mean}}$).}
  \label{fig:1}
\end{figure}

Among out-of-distribution settings, generalization across initial conditions deserves particular attention. When the governing equations, boundary conditions and physical parameters are fixed, all trajectories are generated by the same solution operator and differ only in their initial states. A model that has learned this operator should therefore remain valid for unseen initial conditions, whereas one that has merely fitted the training trajectories need not. Many applications operate in exactly this regime. Numerical weather prediction starts each forecast cycle from a new analysis state and represents forecast uncertainty with ensembles of perturbed initial conditions~\cite{leutbecher2008ensemble,lam2023learning}, and machine-learning weather models trained without the strongest tropical cyclones fail to forecast their intensity~\cite{sun2025gray}. In inertial confinement fusion and other Rayleigh–Taylor-unstable flows, the spectrum of the initial interface perturbation seeds instability growth and influences the subsequent development of the mixing layer~\cite{zhou2017rayleigh,ramaprabhu2005numerical}. Because high-fidelity simulations are expensive, the training data available in these settings typically cover only a few initial conditions, so data efficiency and generalization across initial conditions must be achieved together (Fig.~\ref{fig:1}a).

Data efficiency can be assessed directly by varying the amount of training data, whereas generalization across initial conditions is harder to evaluate. Standard PDE-learning benchmarks commonly split trajectories from the same regime into training and test sets~\cite{takamoto2022pdebench,ohana2024well,koehler2024apebench}, which measures only in-distribution generalization. Evaluating generalization beyond the training distribution is complicated by error accumulation: errors inevitably grow during autoregressive rollout, so the magnitude of the error alone cannot reveal whether a model has learned the underlying evolution law or merely fitted the training data. A more discriminative criterion is whether a model reproduces the qualitatively new structures that develop from unseen initial conditions. A model that produces these structures shows evidence of having learned the governing dynamics, even though its errors still accumulate over time. A model that fails to produce them is more likely fitting the training trajectories. This criterion depends critically on the choice of test cases. If the distribution shift is too large, every model fails and the differences between them disappear. If it is too small, every model succeeds. Therefore, controlled distribution shifts of increasing magnitude are needed to identify where each model's predictions cease to be reliable.

Prior physical knowledge offers one route to data-efficient generalization, and it can enter a model either through the training objective or through the network architecture~\cite{karniadakis2021physics}. Physics-informed neural networks (PINNs)~\cite{raissi2019physics,lu2021deepxde,cuomo2022scientific,zhang2024filtered} take the first route by penalizing residuals of the governing equations, and physics-informed neural operators (PINO)~\cite{li2021physics,wang2021learning,zhao2025lesnets} extend such residual constraints to operator learning. By supplementing observations with physical information, these approaches can reduce reliance on labelled data. However, balancing equation residuals with other training objectives can introduce optimization difficulties~\cite{wang2021understanding,krishnapriyan2021characterizing}.

The second route builds the structure of PDE evolution into the network itself. PDE-Net~\cite{long2018pde} learns moment-constrained convolutional filters that approximate spatial derivatives and combines them into the time derivative (through a symbolic network in PDE-Net~2.0~\cite{long2019pde2}). PeRCNN~\cite{rao2023embedding} encodes known terms with fixed finite-difference stencils and represents unknown polynomial nonlinearities by element-wise products of parallel convolutional branches, learning reaction–diffusion dynamics from sparse, noisy data. PPNN~\cite{liu2024multi} embeds known discretized PDE terms in a coarse-grid residual network and improves generalization and long-term prediction over a black-box counterpart. One-shot operator learning~\cite{jiao2025oneshot} exploits the locality of derivatives to learn a local solution operator from a single PDE solution. These studies show that PDE-inspired architectural structure can improve data efficiency and generalization.

Linear spatial operators and pointwise nonlinear interactions are common building blocks of evolutionary PDEs, including advection–diffusion, Navier–Stokes and reaction–diffusion systems. For example, diffusion involves the Laplacian, nonlinear advection combines state variables with their spatial derivatives, and local reaction terms depend on state values at the same spatial point~\cite{evans2010partial,temam2001navier}. In such systems, the nonlinear operator acting on the state can be approximated by linear spatial operators followed by a pointwise nonlinear map that combines their outputs (Fig.~\ref{fig:1}b). Separating linear operators from local nonlinearities is also a long-standing principle in modelling and computation. Block-oriented models in nonlinear system identification, such as Wiener and Hammerstein models, cascade linear dynamic blocks with static nonlinearities~\cite{Giri2010Block,schoukens2017identification}. Standard neural-operator layers divide these roles differently. In convolutional networks and FNO, a single learned kernel mixes spatial positions and channels jointly, and nonlinearity enters only through an activation function applied to each channel separately~\cite{li2021fourier,kovachki2023neural}, so nonlinear couplings between features are represented only indirectly through the composition of layers.

To this end, we introduce the decoupled neural operator (DNO), which applies this separation in a learned feature space (Fig.~\ref{fig:1}c). DNO performs spatial mixing with channel-shared linear operators and merges channel mixing with the activation into a pointwise MLP that learns the local nonlinear response. The spatial operators are axis-wise linear integral operators with kernels generated by coordinate networks, and both components are learned from trajectories rather than prescribed as derivative stencils, polynomial interactions or known equation terms. As a direct consequence, the spatial operators are lightweight, and most of the model's computation reside in the pointwise MLP. This allocation favours learning from few trajectories: the spatial operators, with few parameters and no dependence on the input state, are constrained to capture structure shared by all states, whereas the MLP is applied identically at every spatial point, so that each training snapshot supplies many samples of the local nonlinear response.

We evaluate DNO on Kolmogorov flow, Rayleigh–B\'{e}nard convection and Rayleigh–Taylor turbulence, which respectively test in-distribution generalization from few trajectories, interpolation and extrapolation in the initial buoyancy amplitude, and transfer across initial perturbation spectra (Fig.~\ref{fig:1}d). In Kolmogorov flow, DNO trained on a single trajectory outperforms the best-performing baseline trained on five. In Rayleigh–B\'{e}nard convection, DNO captures the mean buoyancy profiles and the vertical extent of the plumes beyond the training range, with one-step errors 82\% and 84\% lower than the best baseline at the lower and upper extrapolated amplitudes, respectively. In three-dimensional Rayleigh–Taylor turbulence, DNO trained on a single trajectory reproduces distinct mixing morphologies for initial perturbation spectra spanning more than an order of magnitude in mean wavenumber, whereas the baselines either remain close to the training morphology or produce unphysical structures. Ablations and kernel analyses on Rayleigh–Taylor turbulence further confirm that this spatial-operator design promotes smooth, localized interactions that sustain physically consistent predictions over long rollouts. These results demonstrate that DNO provides an effective inductive bias for spatiotemporal evolution problems of complex PDE systems.

\section*{Results}
\subsection*{Problem formulation}

We adopt a single-input, fixed-timestep formulation: each model receives only the instantaneous state $\bm{u}(t)$ and predicts the state one fixed time step later, so that the target is the solution operator $\mathcal{G}_{\Delta t}:\bm{u}(t)\mapsto\bm{u}(t+\Delta t)$. This design, analogous to a one-step numerical time integrator, prevents the model from extracting temporal dynamics from multiple input frames and requires the single-step map itself to carry the evolution law. At inference, the learned operator $\mathcal{G}_{\theta}$ is applied recursively from a given initial condition to produce an autoregressive rollout, where any one-step error feeds back into subsequent predictions and accumulates over time.

We select three fluid-dynamical systems that impose progressively more demanding forms of generalization. Two-dimensional Kolmogorov flow tests sample efficiency through in-distribution generalization: models are trained on one to five trajectories and evaluated on held-out initial-condition realizations drawn from the same distribution. Two-dimensional Rayleigh–B\'{e}nard convection introduces a controlled initial-condition shift: evaluation includes new realizations at the training amplitudes, parameter interpolation at an unseen intermediate amplitude, and parameter extrapolation beyond the training range. For three-dimensional Rayleigh–Taylor turbulence, only one trajectory is available for training, and the test trajectories span three spectral tiers with mean wavenumbers $k_{\mathrm{mean}}$ ranging over more than an order of magnitude, requiring transfer across qualitatively different initial perturbation spectra.

The baseline architectures are chosen to span the dominant neural-operator paradigms: FNO~\cite{li2021fourier} and the factorized FNO (FFNO)~\cite{tran2023factorized} represent spectral methods that mix spatial information in Fourier space, FactFormer~\cite{li2023factformer} represents attention-based operators, and U-Net~\cite{ronneberger2015unet} represents convolutional encoder-decoders. For each physical system, every architecture is trained from scratch on the same trajectories, with matched peak GPU memory and the same wall-clock training time on identical hardware (Methods). We visualize a suite of complementary quantities, including initial-condition statistics, relative $L^2$ errors, energy spectra, mean buoyancy profiles and mixing diagnostics, to provide a more direct and intuitive comparison of how well the different models generalize. The governing equations and data generation and processing procedures are described in Methods, with further details provided in the cited references.

\subsection*{Learning from few trajectories in Kolmogorov flow}

We first consider two-dimensional Kolmogorov flow at Reynolds number $\mathrm{Re}=1{,}000$. Training uses one to five trajectories with independently sampled initial vorticity fields, and every model is evaluated on 20 held-out trajectories whose initial conditions are drawn from the same distribution. This comparison therefore measures data efficiency rather than robustness to distribution shift.

\begin{figure}[!t]
\centering
\includegraphics[width=\textwidth]{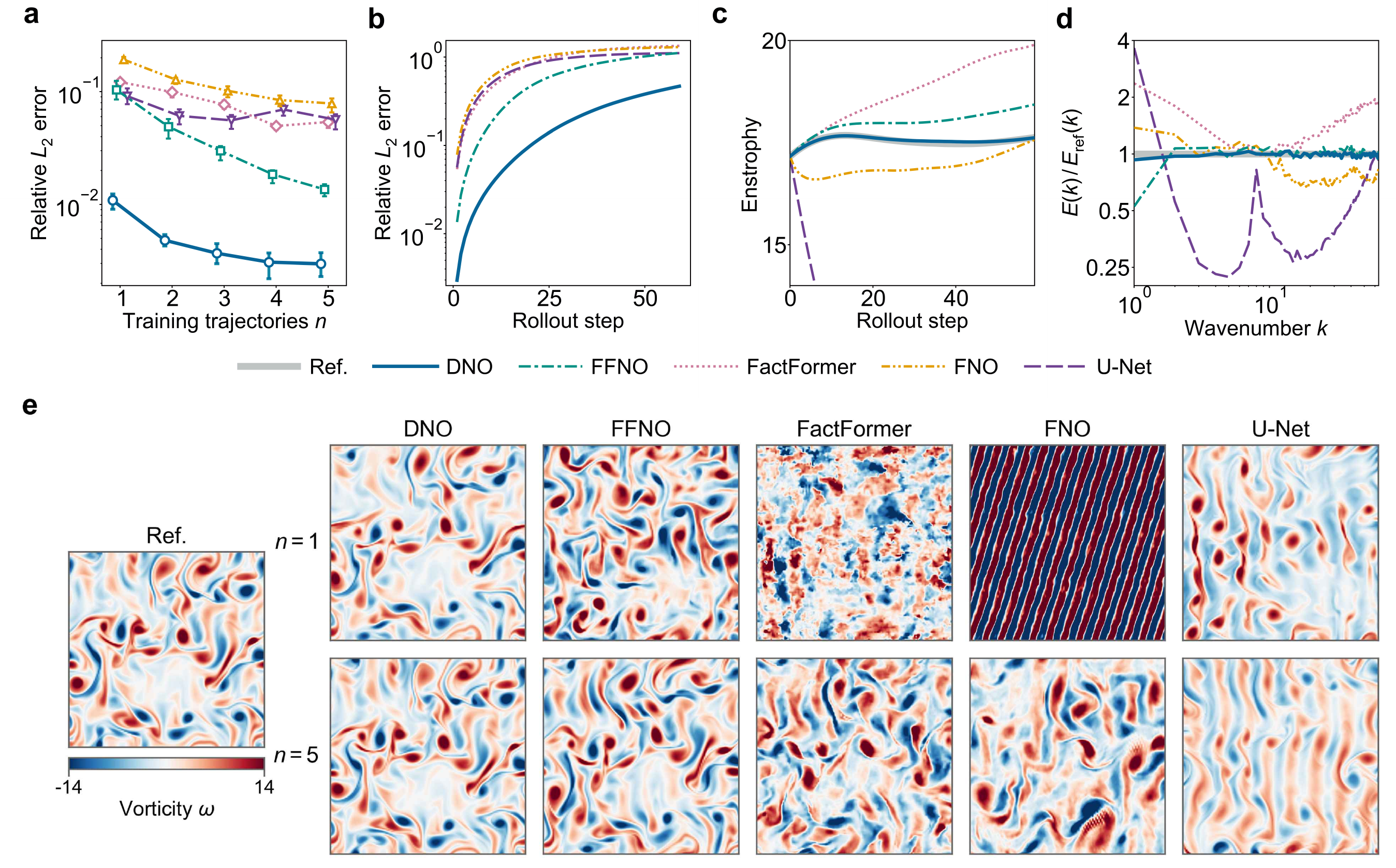}
\caption{\textbf{Two-dimensional Kolmogorov flow at $\mathrm{Re}=1{,}000$.}
\textbf{a}, Mean relative $L^2$ error at rollout step 1 as the number of training trajectories $n$ is varied from 1 to 5. Vertical bars show the interquartile range.
\textbf{b}, Mean relative $L^2$ error throughout the autoregressive rollout for models trained on $n=5$ trajectories.
\textbf{c}, Enstrophy versus rollout step for models trained on $n=5$ trajectories.
\textbf{d}, Kinetic-energy spectrum ratio $E(k)/E_{\mathrm{ref}}(k)$ at rollout step 50 for models trained on $n=5$ trajectories.
\textbf{e}, Reference and predicted vorticity $\omega$ at rollout step 50 for a representative held-out initial condition. Rows correspond to models trained on $n=1$ and $n=5$ trajectories.
In \textbf{a}-\textbf{d}, curves show the mean over 20 held-out initial conditions. The gray solid line in \textbf{c} and \textbf{d} is the reference.}
\label{fig:2}
\end{figure}

DNO has the lowest mean relative $L^2$ error at rollout step 1 for every training-set size (Fig.~\ref{fig:2}a). With five trajectories the error is 0.0030, compared with 0.014 for FFNO, the best-performing baseline, a 4.6-fold reduction. A DNO trained on a single trajectory already reaches 0.011, which is below the 0.014 of that five-trajectory FFNO. Adding data still helps: going from one trajectory to five cuts the DNO one-step error by 73\%. FactFormer, U-Net and FNO also improve with $n$, but even at $n=5$ they remain in the range 0.054-0.079.

Fig.~\ref{fig:2}b shows the mean relative $L^2$ error throughout the autoregressive rollout for models trained on five trajectories. DNO remains lowest at every step: 0.036 at step 10, compared with 0.184 for FFNO, and 0.381 at step 50, compared with 1.019, a 63\% reduction.

Enstrophy measures the intensity of vorticity in the flow. Fig.~\ref{fig:2}c shows this quantity throughout the rollout for models trained on five trajectories. The reference stays nearly stationary, and DNO follows it. U-Net loses more than half of the enstrophy, FactFormer drifts upward, and FNO and FFNO remain closer to the reference enstrophy. The kinetic-energy spectrum ratio $E(k)/E_{\mathrm{ref}}(k)$ at step 50 resolves the same flow by scale: DNO stays close to unity across all wavenumbers, and FFNO is the next closest (Fig.~\ref{fig:2}d).

Fig.~\ref{fig:2}e compares vorticity $\omega$ at step 50, with rows corresponding to models trained on $n=1$ and $n=5$ trajectories. DNO remains closest to the reference in both rows and accurately predicts the positions and structure of the vortices. The single-trajectory prediction is already closer to the reference than FFNO trained on five trajectories. FactFormer and FNO require more training trajectories than the other architectures to recover a coherent vorticity field. At $n=1$, FactFormer produces a grainy, unstructured field and FNO collapses into diagonal stripes. At $n=5$ both yield an organized vorticity field, yet remain farther from the reference than DNO trained on one trajectory.

\subsection*{Transfer across initial amplitudes in Rayleigh–B\'{e}nard convection}

We next consider two-dimensional Rayleigh–B\'{e}nard convection at Rayleigh number $\mathrm{Ra}=10^{8}$ and Prandtl number $\mathrm{Pr}=2$, in a horizontally periodic domain $[0,4]\times[0,1]$ bounded by no-slip, fixed-temperature walls \cite{ohana2024well}. The initial buoyancy amplitude $\delta b_0$ sets the available potential energy that drives the convective instability, with larger values producing stronger plumes and more vigorous mixing. It therefore supplies a physically meaningful parameter that can be varied to shift the initial condition in a controlled manner. In this experiment, training uses only two trajectories, at $\delta b_0=0.4$ and $0.8$. We evaluate one held-out trajectory at each of five amplitudes. The trajectories at $\delta b_0=0.4$ and $0.8$ provide new realizations at the training amplitudes, $\delta b_0=0.6$ tests parameter interpolation, and $\delta b_0=0.2$ and $1.0$ test extrapolation.

\begin{figure}[!t]
\centering
\includegraphics[width=\textwidth]{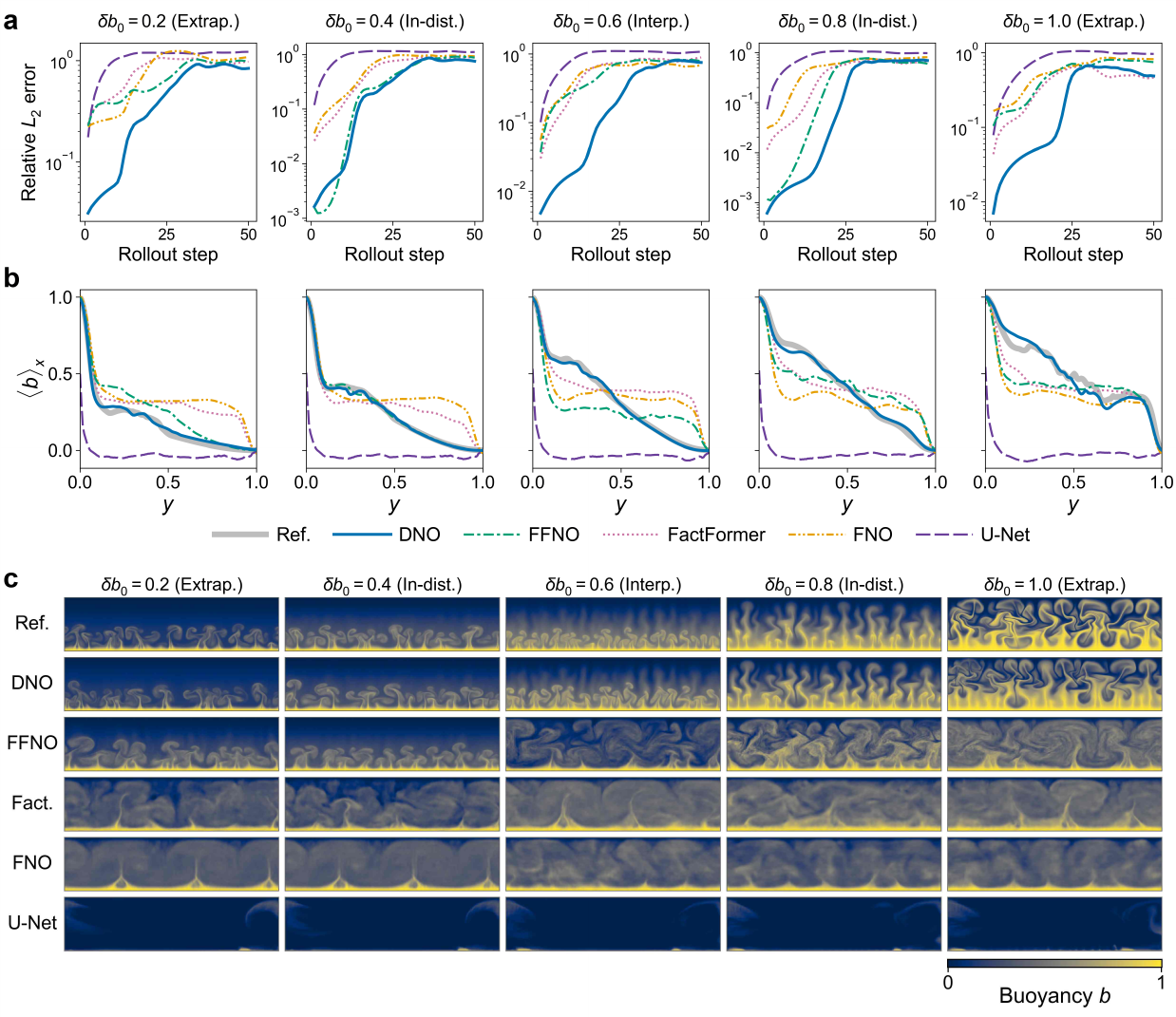}
\caption{\textbf{Two-dimensional Rayleigh–B\'{e}nard convection at $\mathrm{Ra}=10^{8}$ and $\mathrm{Pr}=2$.}
\textbf{a}, Relative $L^2$ error over 50 autoregressive steps for one held-out trajectory at each initial buoyancy amplitude $\delta b_0$. Training used $\delta b_0=0.4$ and $0.8$. Evaluation covers in-distribution cases with new random realizations at these amplitudes, parameter interpolation at $\delta b_0=0.6$, and parameter extrapolation at $\delta b_0=0.2$ and $1.0$.
\textbf{b}, Horizontally averaged buoyancy $\langle b\rangle_x$ as a function of wall-normal coordinate $y$ at rollout step 25.
\textbf{c}, Reference and predicted buoyancy fields at rollout step 25, shown on a common colour scale.
Within each column, all three panels show the same trajectory. Fact.\ denotes FactFormer.}
\label{fig:3}
\end{figure}

Fig.~\ref{fig:3}a shows how the relative $L^2$ error evolves over 50 rollout steps. At the training amplitudes, DNO and FFNO both have one-step errors of order $10^{-3}$. At $\delta b_0=0.4$, FFNO starts slightly below DNO ($1.58\times10^{-3}$ versus $1.64\times10^{-3}$), but by step 50 its error reaches $0.879$, compared with $0.754$ for DNO. At the interpolation amplitude $\delta b_0=0.6$, DNO has a one-step error of $4.78\times10^{-3}$, compared with $3.00\times10^{-2}$ for FactFormer, the closest baseline at that step. At the extrapolation amplitudes $\delta b_0=0.2$ and $1.0$, DNO has one-step errors of $3.12\times10^{-2}$ and $7.05\times10^{-3}$, respectively. Relative to the best baseline at each amplitude, these errors correspond to reductions of 82\% (U-Net) and 84\% (FactFormer), respectively. By step 25, DNO has the lowest error at all five amplitudes. At step 50 it retains the lowest error at $\delta b_0=0.2$ and $0.4$.

At rollout step 25, DNO closely follows the reference profile of horizontally averaged buoyancy $\langle b\rangle_x$ across all five initial amplitudes (Fig.~\ref{fig:3}b). The two extrapolation cases show how the profile changes with amplitude. At $\delta b_0=0.2$, the mean buoyancy approaches zero over much of the upper half of the cell. At $\delta b_0=1.0$, appreciable buoyancy extends nearly to the upper wall. The buoyancy fields at step 25 show this change in plume height directly (Fig.~\ref{fig:3}c). At $\delta b_0=0.2$, the plumes in both the reference and DNO fields are confined to the lower half of the cell. At $\delta b_0=1.0$, they extend nearly to the upper wall in both fields, although some individual plumes differ in shape and position. FFNO also produces plumes near the lower wall at $\delta b_0=0.2$, but at $\delta b_0=0.6$ its plumes already span most of the cell while the reference plumes remain concentrated near the bottom. Supplementary Fig.~S1 compares the evolution of the DNO and FFNO buoyancy fields.

\subsection*{Transfer across initial perturbation spectra in Rayleigh–Taylor turbulence}

The Rayleigh–Taylor instability develops when a heavy fluid is supported above a lighter one in a gravitational field. We consider the three-dimensional miscible case on the unit cube $[0,1]^3$ with periodic lateral boundaries and free-slip top and bottom walls, at Atwood number $\mathrm{At}=1/4$ \cite{ohana2024well}. The two-fluid interface is given a small displacement whose horizontal energy spectrum follows a log-normal profile parameterized by a central wavenumber $\mu$ and a logarithmic width $\sigma$ (Methods, Eq.~\ref{eq:rtspectrum}). Different $(\mu,\sigma)$ produce initial interfaces with different characteristic wavelengths and spectral breadths, and therefore drive qualitatively different mixing evolutions.

\begin{figure}[!t]
\centering
\includegraphics[width=\textwidth]{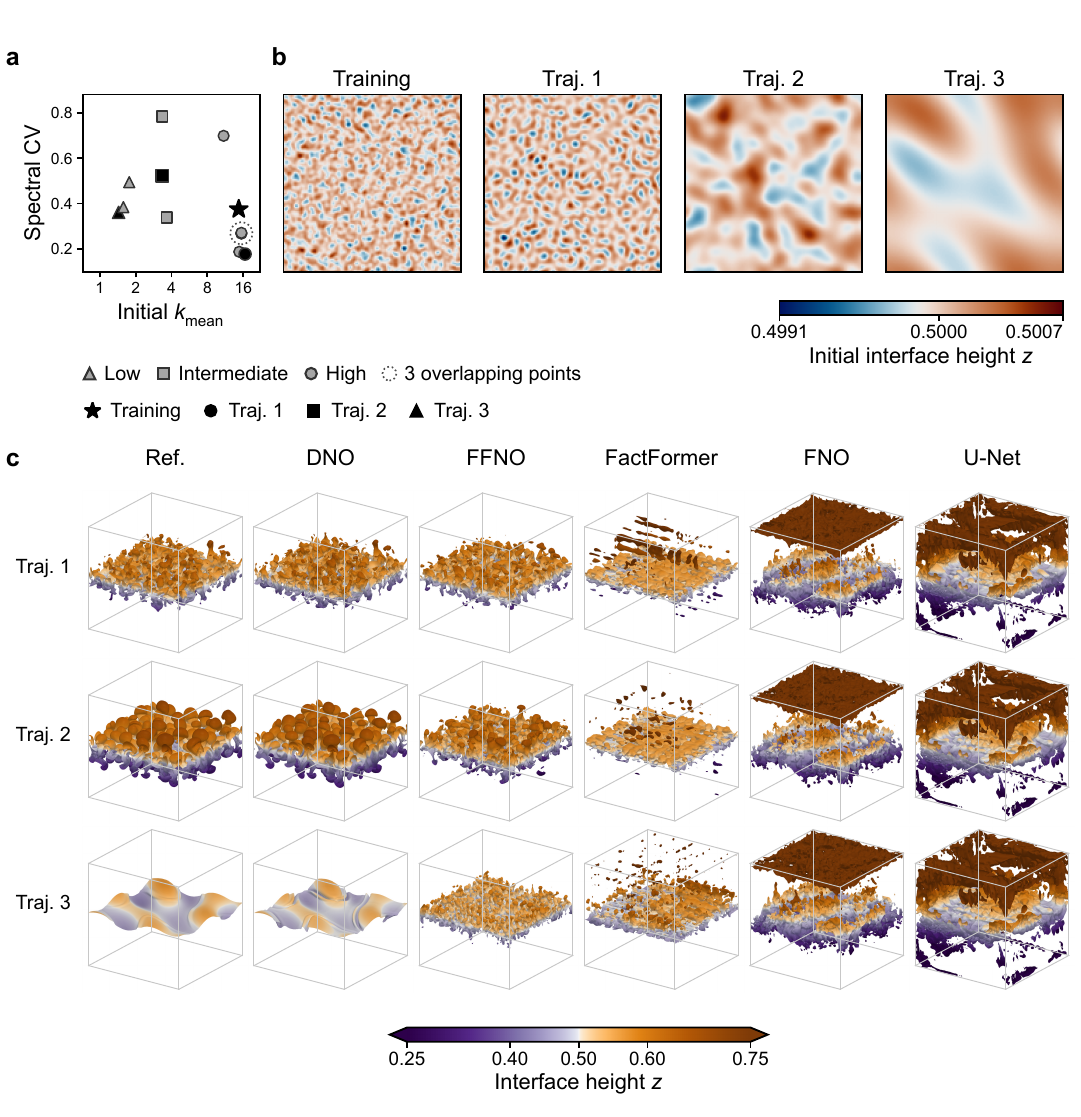}
\caption{\textbf{Generalization across initial perturbation spectra in three-dimensional Rayleigh--Taylor turbulence.}
\textbf{a}, Spectral mean wavenumber $k_{\mathrm{mean}}$ and coefficient of variation (CV) of the initial interface displacement for one training trajectory and 12 test trajectories. Marker shapes indicate spectral tiers; black markers identify the training case and Traj.~1--3. Dotted circles indicate three overlapping test points.
\textbf{b}, Top views of the initial interface for the training case and Traj.~1--3. The interface is defined by the midpoint-density isosurface $\rho=0.8$ between the light ($\rho=0.6$) and heavy ($\rho=1.0$) fluids.
\textbf{c}, Reference and predicted interfaces at rollout step 45 for Traj.~1--3. All models are trained on the same single trajectory and colours indicate interface height.}
\label{fig:4}
\end{figure}

To characterize each trajectory we compute two statistics directly from the initial interface displacement field: the spectral mean wavenumber $k_{\mathrm{mean}}$ and the spectral coefficient of variation ($\mathrm{CV}$). These two quantities locate each trajectory in the initial-condition atlas shown in Fig.~\ref{fig:4}a and provide a model-free measure of the distance between any test trajectory and the training condition. Training uses a single trajectory whose initial perturbation spectrum is concentrated at high wavenumbers ($k_{\mathrm{mean}}\approx15$). The 12 test trajectories fall into three tiers that are progressively farther from the training condition: a high-$k_{\mathrm{mean}}$ tier ($k_{\mathrm{mean}}\approx11$-$16$), most of which have narrower spectra than the training case, an intermediate tier ($k_{\mathrm{mean}}\approx3$-$4$), and a low-$k_{\mathrm{mean}}$ tier ($k_{\mathrm{mean}}\approx1$-$2$) that produces the longest-wavelength structures. Within each tier, trajectories also differ in spectral width and in the random Fourier phases that set the spatial pattern of the perturbation. We select one representative trajectory from each tier. The top views of the initial interface (Fig.~\ref{fig:4}b) show that Traj.~1 (high $k_{\mathrm{mean}}$) has a central wavenumber and fine-scale interface similar to those of the training case, whereas Traj.~2 (intermediate $k_{\mathrm{mean}}$) and Traj.~3 (low $k_{\mathrm{mean}}$) consist of progressively larger patches. Because the governing equations and physical parameters are identical across all cases, differences in performance arise solely from the change in the initial perturbation spectrum.

\begin{figure}[!t]
\centering
\includegraphics[width=0.9\textwidth]{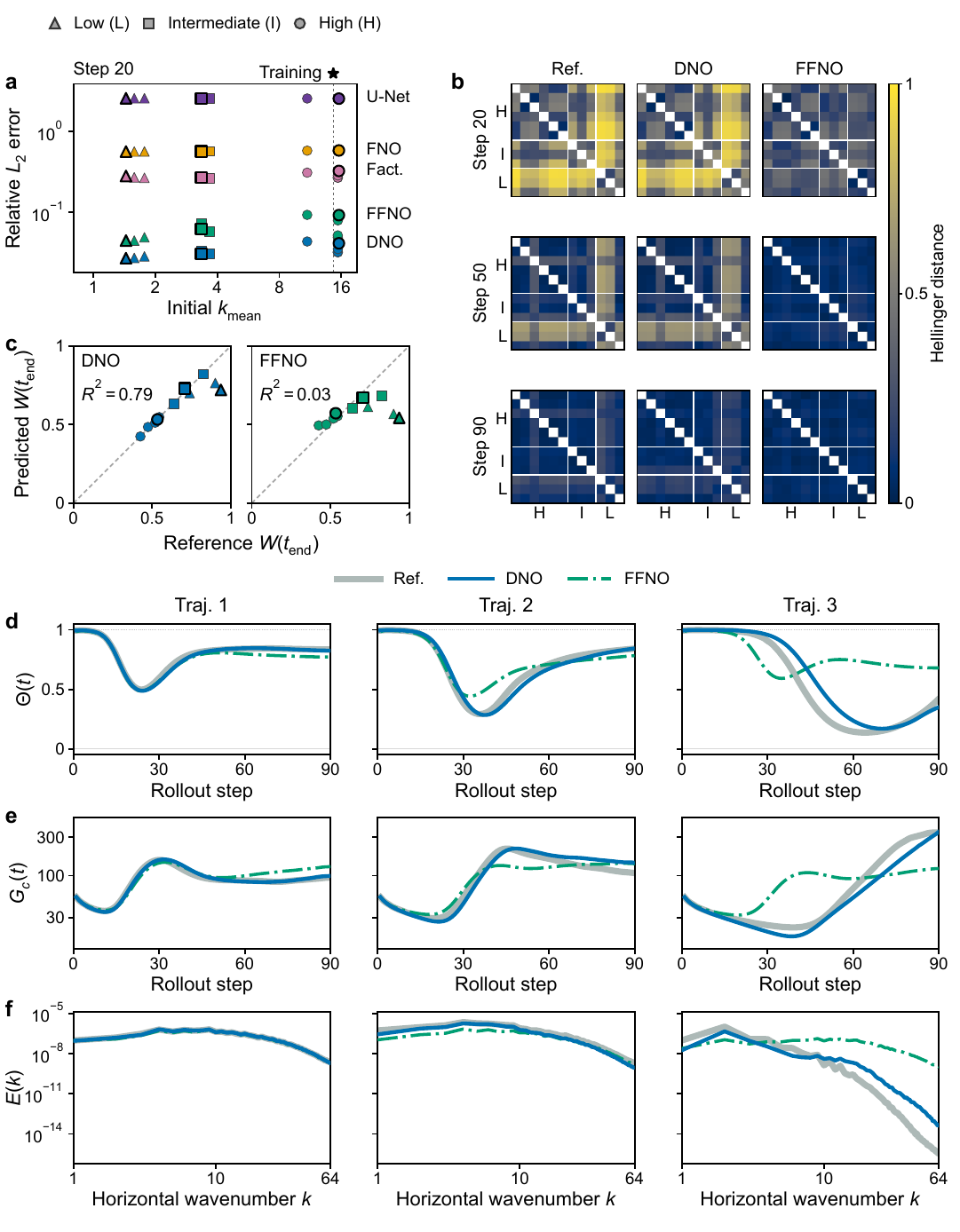}
\caption{\textbf{Quantitative assessment of spectral generalization in three-dimensional Rayleigh--Taylor turbulence.}
\textbf{a}, Step-20 relative $L^2$ error versus initial $k_{\mathrm{mean}}$ for 12 test trajectories; shapes denote spectral tiers (Fig.~\ref{fig:4}a), bold outlines mark Traj.~1--3, and the star marks the training $k_{\mathrm{mean}}$ (Fact., FactFormer).
\textbf{b}, Pairwise Hellinger distances between normalized spectra for the reference, DNO and FFNO at steps 20, 50 and 90.
\textbf{c}, Predicted versus reference mixing-layer thickness $W(t_{\mathrm{end}})$ at step 90.
\textbf{d,e}, Density-based mixing ratio $\Theta(t)$ and mean squared scalar gradient $G_c(t)$ for Traj.~1--3.
\textbf{f}, Horizontal kinetic-energy spectra $E(k)$ at step 45 for Traj.~1--3.}
\label{fig:5}
\end{figure}

Fig.~\ref{fig:4}c shows the density interface $\rho=0.8$ at rollout step 45 for the three representative trajectories. The three tiers produce different reference flows: Traj.~1 develops many fine bubbles and spikes; Traj.~2 forms larger mushroom-shaped structures; and in Traj.~3 the interface is still a smooth long-wavelength undulation. DNO reproduces all three morphologies, including the smooth interface of Traj.~3. FFNO approximates the Traj.~1 reference, but its Traj.~2 structures are finer than the reference, and its Traj.~3 prediction develops a fine-scale mixing layer resembling the training trajectory rather than the long-wavelength reference interface. FactFormer, FNO and U-Net fail to recover a physically consistent interface in any of the three cases: FactFormer produces fragmented horizontal sheets, FNO generates a spurious interface near the top of the domain, and U-Net scatters interface fragments throughout the domain. Among the tested architectures, only DNO visibly adapts its prediction to the unseen initial perturbation spectrum, as also seen in the three-dimensional vortical structures (Supplementary Fig.~S2).

Fig.~\ref{fig:5}a shows the relative $L^2$ error at rollout step 20 for each of the 12 test trajectories. DNO has the lowest error on every trajectory, between 0.027 and 0.043, compared with 0.045-0.093 for FFNO, the best-performing baseline. FactFormer, FNO and U-Net reach 0.27-0.33, 0.57-0.59 and about 2.6, respectively. For every model the error changes little with $k_{\mathrm{mean}}$, and the DNO error on the low-$k_{\mathrm{mean}}$ tier is even slightly lower than on the high-$k_{\mathrm{mean}}$ tier. The error magnitude alone therefore does not reveal whether a model transfers to the new initial spectra.

Fig.~\ref{fig:4}c shows qualitatively that only DNO adapts to the unseen initial spectra. To quantify this, we compare DNO with FFNO, the best-performing baseline, through the horizontal kinetic-energy spectrum $E(k)$, where $k=\sqrt{k_x^2+k_y^2}$ is the horizontal wavenumber, and three mixing diagnostics, each defined in Methods. We first compute the Hellinger distance between the normalized spectra of every pair of trajectories (Fig.~\ref{fig:5}b). This distance measures how different the spectral shapes of two flows are, independent of their total energy. In the reference, the matrix at step 20 shows a clear block structure: trajectories from different tiers are far apart, and the mean pairwise distance is 0.56. As the mixing layer develops, the flows progressively lose memory of their initial spectra, and the mean distance decreases to 0.28 at step 50 and 0.12 at step 90. DNO reproduces both the block structure and its decay, with mean distances of 0.55, 0.28 and 0.11 at the three steps. The FFNO matrices show much weaker contrast, with mean distances of 0.30 at step 20 and 0.07 at step 50, indicating that FFNO largely fails to distinguish the effects of different initial perturbations.

The mixing-layer thickness $W$ is constructed from the horizontally averaged concentration and therefore measures the first-order growth of the mixed region. At step 90, DNO attains $R^2=0.79$ across the 12 test trajectories and follows the identity line as the reference $W(t_{\mathrm{end}})$ varies with spectral tier (Fig.~\ref{fig:5}c). The largest departures occur on the low-$k_{\mathrm{mean}}$ tier, where DNO slightly underestimates the thickest mixing layers. FFNO yields $R^2=0.03$: its predictions lie between 0.50 and 0.68 while the reference values range from 0.43 to 0.94, so the predicted thickness is nearly independent of the true value.

The mixing ratio $\Theta$ compares the mixing within the layer with that implied by the horizontally averaged concentration profile, and the mean squared scalar gradient $G_c$ measures the sharpness of the density interfaces. For Traj.~1, the reference, DNO and FFNO follow the same initial drop of $\Theta$ to a minimum of about 0.49 near step 24 and the subsequent recovery (Fig.~\ref{fig:5}d). For Traj.~2, the reference reaches a minimum of 0.29 at step 36 and DNO reaches 0.28 at step 38, whereas FFNO reaches only 0.44 at step 32. For Traj.~3, the reference minimum of 0.14 occurs at step 64, reflecting the slower growth of long-wavelength perturbations. DNO captures this delay, with a minimum of 0.17 at step 70, whereas FFNO drops early to 0.59 at step 35 and then changes little, following a time scale close to that of the high-$k_{\mathrm{mean}}$ flows. $G_c$ shows the same pattern (Fig.~\ref{fig:5}e). For Traj.~3, the reference $G_c$ is 24 at step 45 and rises to 344 at step 90, and DNO gives 21 and 352, whereas FFNO already reaches 109 at step 45 and then levels off near 120.

The horizontal kinetic-energy spectra $E(k)$ at step 45 (Fig.~\ref{fig:5}f) compare predicted and reference energy content wavenumber by wavenumber. For Traj.~1, the DNO, FFNO and reference spectra nearly coincide. For Traj.~2, FFNO underestimates the energy at low and intermediate wavenumbers, whereas DNO stays close to the reference. For Traj.~3, DNO reproduces the low-wavenumber peak but overestimates the energy at $k\gtrsim10$, and FFNO overestimates the high-wavenumber energy by several orders of magnitude, consistent with its fine-scale structures in Fig.~\ref{fig:4}c. Across Traj.~1--3, the FFNO curves of $\Theta$, $G_c$ and $E(k)$ are highly similar to one another, whereas the reference curves differ markedly between tiers (Fig.~\ref{fig:5}d--f). This similarity suggests that FFNO may just reproduce the structure of the training trajectory. Together, the interface morphology, spectral diversity, mixing-layer thickness, mixing statistics and energy spectra show that a single training trajectory is enough for DNO to learn an evolution operator that transfers across initial perturbation spectra spanning more than an order of magnitude in $k_{\mathrm{mean}}$.

\subsection*{Role of coordinate-conditioned kernels and locality bias}

To isolate why DNO's spatial operator sustains accurate out-of-distribution rollouts from a single training trajectory, we ablate its two core kernel design choices on three-dimensional Rayleigh–Taylor turbulence: generating each axial kernel continuously via a coordinate MLP rather than independent discrete weights, and modulating it with the learnable decay envelope $w_\lambda(\xi)=\lambda^{-|\xi|}$ (Methods, Eq.~\ref{eq:kernel}). Keeping the remaining architecture, single-trajectory data and computational budget fixed (Methods; Supplementary Table~S5), we compare DNO against two matched-budget ablations within the same input-independent Toeplitz class: DNO-conv, which replaces both components with unconstrained per-displacement filter taps, and DNO (w/o decay), which retains the coordinate MLP without $w_\lambda(\xi)$.

\begin{figure}[!t]
\centering
\includegraphics[width=0.95\textwidth]{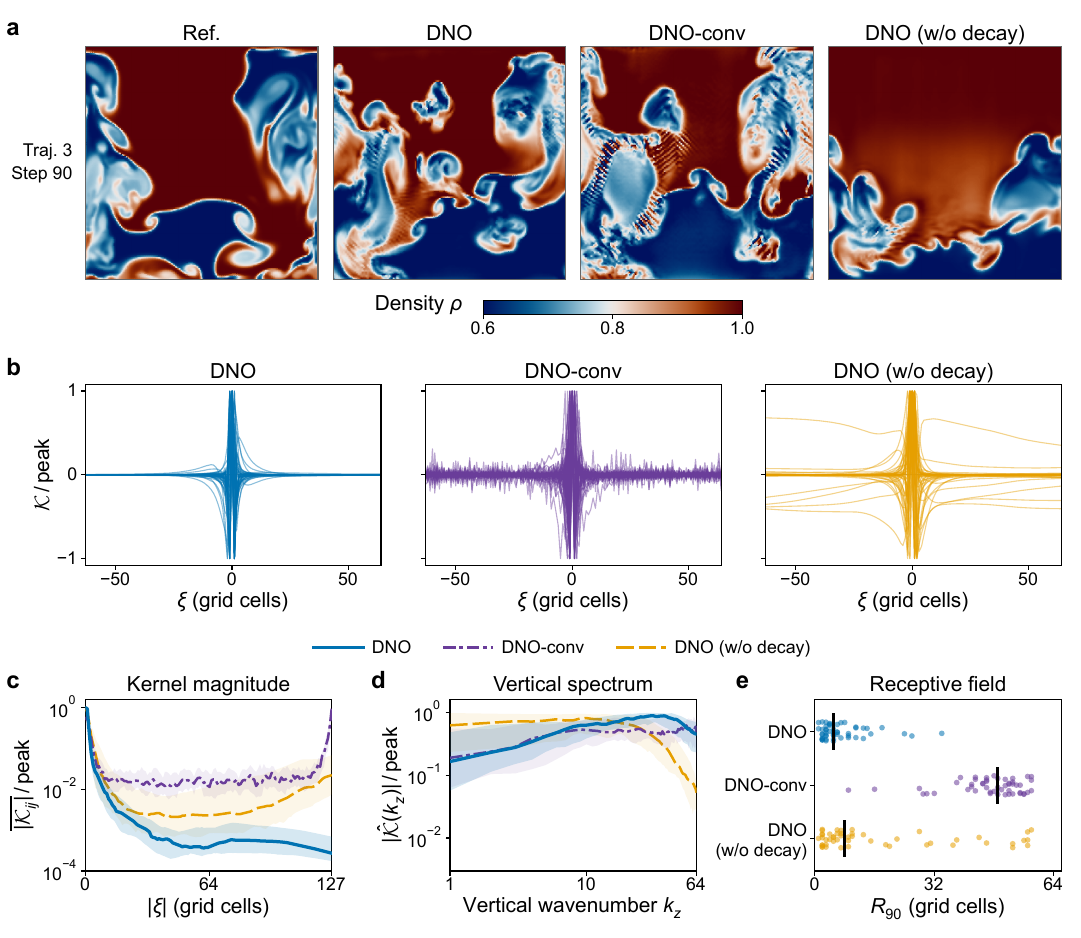}
\caption{\textbf{Ablation of the axial kernel and kernel diagnostics in three-dimensional Rayleigh--Taylor turbulence.}
\textbf{a}, Vertical density cross-sections ($\rho$) at rollout step 90 for Traj.~3, comparing the reference with DNO, DNO-conv and DNO (w/o decay) under matched budgets.
\textbf{b}, Centre-row profiles $\mathcal{K}(\xi)$ of all 50 vertical ($z$-axis) kernels ($L=5$, $H=10$; $n_z=128$) versus grid-cell displacement $\xi$.
\textbf{c}, Distance-averaged kernel magnitude $\overline{|\mathcal{K}_{ij}|}$ over grid-point pairs separated by $|\xi|$.
\textbf{d}, Normalized vertical Fourier spectra $|\hat{\mathcal{K}}(k_z)|$ of the centre-row profiles.
\textbf{e}, Effective receptive-field radius $R_{90}$ containing $90\%$ of the centre-row absolute weight; vertical black bars mark medians.
Curves in \textbf{b}--\textbf{d} are peak-normalized; lines and shaded bands in \textbf{c,d} show medians and interquartile ranges across layer--head pairs.}
\label{fig:6}
\end{figure}

We evaluate all three models on Traj.~3, the low-$k_{\mathrm{mean}}$ test case farthest from the high-wavenumber training trajectory. On single-step prediction across held-out snapshots, their relative $L^2$ errors are comparable—$0.029$ for DNO, $0.027$ for DNO-conv and $0.034$ for DNO (w/o decay) (Supplementary Table~S5)—yet over a 90-step autoregressive rollout they diverge sharply (Fig.~\ref{fig:6}a; full rollout in Supplementary Fig.~S3). Only DNO preserves the large-scale plume morphology of the reference at step 90, maintaining sharp, coherent interfaces across the height of the domain. Although freely adjustable taps allow DNO-conv to achieve a slightly lower one-step error, pronounced grid-scale dispersive oscillations emerge along the interfaces and fill much of the mixing interior by step 90. DNO (w/o decay) fails in the opposite manner: interfacial growth is damped, leaving the mixing region overly diffuse and confined to the lower half of the domain while the upper half remains nearly featureless. Thus, neither the coordinate-conditioned kernel nor the decay envelope suffices on its own to maintain physically faithful predictions over a long rollout.

Direct inspection of all 50 learned vertical ($z$-axis) kernels—along the non-periodic direction of gravity and mixing-layer growth—explains both failure modes (Fig.~\ref{fig:6}b--e). In physical space, DNO learns smooth, sharply localized centre-row profiles $\mathcal{K}(\xi)$ concentrated near $\xi=0$ (Fig.~\ref{fig:6}b). DNO-conv shares a similar central peak, but its unconstrained neighbouring taps produce persistent, noise-like low-amplitude oscillations across the entire column; these abrupt tap-to-tap variations inject short-wavelength errors that accumulate into the dispersive ripples at step 90. Generating kernels with a coordinate MLP in DNO (w/o decay) removes this noise and yields smooth profiles, yet without the decay envelope a subset of heads develops broad, non-decaying tails spanning the vertical column. Quantitatively, DNO attenuates the distance-averaged kernel magnitude $\overline{|\mathcal{K}_{ij}|}$ smoothly by more than three orders of magnitude at large separations, whereas DNO-conv plateaus near $10^{-2}$ and both ablations turn upward beyond $|\xi|\gtrsim 100$ grid cells (Fig.~\ref{fig:6}c). Under single-trajectory training, unconstrained filters and unmodulated coordinate networks can therefore overfit spurious long-range couplings that remain benign in one-step loss but impair long-term generalization, whereas DNO's decay envelope systematically suppresses them.

The vertical Fourier spectra $|\hat{\mathcal{K}}(k_z)|$ and effective receptive-field radii $R_{90}$ reveal how the coordinate MLP and decay envelope act synergistically (Fig.~\ref{fig:6}d,e). In spectral space (Fig.~\ref{fig:6}d), DNO-conv retains a broad high-wavenumber response at the cost of dispersive overfitting, whereas a bare coordinate MLP in DNO (w/o decay) eliminates high-wavenumber noise but rolls off steeply at large $k_z$, attenuating fine-scale sensitivity and contributing to the overly diffuse mixing in Fig.~\ref{fig:6}a. DNO resolves this trade-off: multiplying the smooth coordinate MLP by the learnable decay envelope concentrates kernel weight near $\xi=0$, restoring strong high-wavenumber sensitivity to resolve sharp gradients while preserving physical-space smoothness. Correspondingly, widespread far-field taps dominate the cumulative weight of DNO-conv despite its central core (median $R_{90}=49$ grid cells; $84\%$ above $40$), while DNO (w/o decay) achieves a compact median ($8$ grid cells) with long-range outlier heads exceeding $50$ grid cells; DNO remains tightly and consistently localized across heads (median $5$ grid cells; Fig.~\ref{fig:6}e). Together, these diagnostics demonstrate the effectiveness of DNO's design: the coordinate MLP enforces smoothness to suppress dispersive oscillations, while the decay envelope eliminates spurious long-range couplings and preserves fine-scale spectral sensitivity over long rollouts. For completeness, results for two additional spatial-operator variants—spectral channel mixing (DNO-Fourier) and input-dependent axial attention (DNO-attn)—are provided in Supplementary Section~D (Supplementary Figs.~S3 and S4; Supplementary Tables~S4 and S5), where both perform markedly worse under the same single-trajectory budget.

\FloatBarrier
\section*{Discussion}

The central finding of this work is that factorizing each network layer into linear spatial operators and a pointwise nonlinear map provides an effective structural prior for learning PDE dynamics from few trajectories. Across Kolmogorov flow, Rayleigh–B\'{e}nard convection and Rayleigh–Taylor turbulence, DNO produces lower rollout errors and more faithfully recovers the relevant flow structures and physical diagnostics than the baseline architectures trained under matched computational budgets. These results demonstrate that decoupled spatial–nonlinear organization is an effective inductive bias for data-efficient learning and transfer to unseen initial conditions.

The three experiments probe progressively more demanding aspects of this capability. In Kolmogorov flow, where the training and test trajectories are drawn from the same distribution, DNO learns accurate dynamics from one to five trajectories and therefore improves sample efficiency through in-distribution generalization. Rayleigh–B\'{e}nard convection introduces a controlled shift in the initial buoyancy amplitude, under which DNO captures how the mean buoyancy profile and plume extent vary with initial amplitude in both interpolation and extrapolation. In Rayleigh–Taylor turbulence, a model trained on a single trajectory adapts to unseen initial perturbation spectra spanning more than an order of magnitude in mean wavenumber and reproduces the resulting changes in mixing morphology, whereas FFNO predictions remain close to the training-spectrum structure and the other baselines fail to produce physically consistent mixing layers. Together, these results show that the benefit of DNO extends beyond in-distribution generalization to the transfer of learned dynamics across substantially different initial conditions.

These observations are consistent with the division of labour imposed by the DNO architecture. The coordinate-conditioned linear operators generate spatial bases using the same input-independent transformations for every state, while the pointwise nonlinear map learns the nonlinear response over these bases to represent the local evolution. The architecture therefore narrows the hypothesis space without prescribing the governing equation or individual differential operators, providing a structural explanation for its data efficiency and generalization. Kernel visualizations for Rayleigh–Taylor turbulence further support this interpretation: the coordinate MLP favours smooth spatial kernels, while the decay envelope suppresses long-range couplings, consistent with the improved rollout behaviour observed in the ablations (Fig.~\ref{fig:6}; Supplementary Section~D). These observations are also consistent with the analysis in Methods, which shows that the decoupled factorization retains the differential operators of the governing equations and constrains the operators DNO can approximate only through translation equivariance (Propositions~\ref{prop:axial}--\ref{prop:equivariance}; Supplementary Section~A).

The present work uses structured grids, where the axial factorization maps naturally onto tensor-product coordinates. Extending the decoupled formulation to unstructured discretizations—for example by replacing the axial operators with a spatial decomposition that does not rely on globally defined coordinate directions—is a natural next step, as the coordinate-conditioned MLP kernels can in principle be evaluated between arbitrary point pairs. A second direction is joint training across families of PDE parameters: the current experiments fix the governing equations and vary only the initial conditions, and training on data that simultaneously span different Reynolds, Rayleigh or Atwood numbers, initial fields and time steps will test whether a single DNO can generalize across physical regimes as well as initial conditions.

\section*{Methods}
\subsection*{Structured formulation of PDE dynamics}
We consider a general class of nonlinear spatiotemporal dynamical systems governed by partial differential equations (PDEs). Let $\bm{u}(\bm{x},t)\in\mathbb{R}^{d_u}$ denote the state variable defined on a spatial domain $\Omega\subset\mathbb{R}^{d}$ and a temporal interval $t\in[0,T]$. The evolution of the physical system can be generally expressed as
\begin{equation}
\frac{\partial \bm{u}(\bm{x},t)}{\partial t}
=
\mathcal{F}
\left(
\bm{x},t,\bm{u},\nabla \bm{u},\nabla^2\bm{u},\cdots
\right),
\label{eq:general}
\end{equation}
where $\mathcal{F}$ is the nonlinear evolution operator. In this general form, spatial extraction and nonlinear response are entangled: $\mathcal{F}$ acts jointly on the state and all its spatial derivatives.

Separating linear dynamics from static nonlinearities is a classical modelling approach in nonlinear system identification, as exemplified by Wiener and Hammerstein models~\cite{Giri2010Block,schoukens2017identification}. In Wiener models, a linear dynamic block is followed by a static nonlinear map. We adopt this modelling principle for PDE dynamics by separating linear spatial operations from a pointwise nonlinear response. The linear operators generate spatial bases from the instantaneous state, and the pointwise map combines these bases to represent the local evolution. We therefore write
\begin{equation}
\frac{\partial  \bm u(\bm x,t)}{\partial t}
=
\mathcal{N}
\left(
\mathcal{L}_{1}\bm u(\bm x,t),
\mathcal{L}_{2}\bm u(\bm x,t),
\cdots,
\mathcal{L}_{K}\bm u(\bm x,t)
\right),
\label{eq:factorization}
\end{equation}
where $\mathcal{L}_{k}$ denotes the $k$th linear spatial operator, such as the gradient, divergence, Laplacian, or a more general linear integral operator, $K$ is the number of kernels, and $\mathcal{N}$ denotes the local nonlinear response over the resulting spatial bases. Here, $\mathcal{N}$ does not explicitly depend on the spatial coordinate.

The outputs of the linear operators form the spatial bases: these operators propagate information across space and select the relevant spatial scales. $\mathcal{N}$ is a pointwise map that couples the state variables and learns the nonlinear relations among those scales. In conventional convolutions and FNO's spectral convolutions, spatial and channel mixing are jointly parameterized, whereas DNO separates spatial mixing from the subsequent pointwise nonlinear map.

\subsection*{Decoupled neural operator}

We propose the decoupled neural operator (DNO), which takes a single snapshot of the state $\bm{u}(t)\in\mathbb{R}^{d_u}$ as input and learns a parametric approximation $\mathcal{G}_{\theta}\approx\mathcal{G}_{\Delta t}$ of the finite-time map $\bm{u}(t)\mapsto\bm{u}(t+\Delta t)$, where $\theta$ collects all trainable parameters. A pointwise affine lifting $\mathbb{R}^{d_u}\to\mathbb{R}^{c}$ first maps $\bm{u}(t)$ to a latent feature field $\bm{v}^{(0)}\in\mathbb{R}^{c}$; $L$ stacked DNO layers then act in this feature space, producing $\bm{v}^{(1)},\ldots,\bm{v}^{(L)}\in\mathbb{R}^{c}$; and a pointwise affine projection $\mathbb{R}^{c}\to\mathbb{R}^{d_u}$ maps $\bm{v}^{(L)}$ to the predicted state $\widehat{\bm{u}}(t+\Delta t)\in\mathbb{R}^{d_u}$.

Each DNO layer follows the factorization in equation~\eqref{eq:factorization}. Linear spatial operators generate spatial bases from the layer input, and a pointwise nonlinear map learns the nonlinear response over these bases. We further require that these linear operators be decomposed into axis-specific operators, each approximated by a global integral operator along that axis.

The axial operator along each coordinate direction is realized as a global integral whose kernel depends only on relative displacement along that axis. For two points $x_i$ and $x_j$, the displacement is defined as
\begin{equation}
\xi_{ij}=x_i-x_j.
\end{equation}
Each spatial axis $\alpha$ is assigned a separate coordinate MLP that maps $\xi$ to $HL$ kernel values, one for each head-layer pair. We parameterize the kernel used by head $h$ of layer $l$ along axis $\alpha$ as
\begin{equation}
\mathcal{K}_{\alpha,h}^{(l)}(\xi)
=
\bigl[\mathrm{MLP}_{\alpha}(\xi)\bigr]_{(h,l)}
\,w_{\lambda}(\xi),
\label{eq:kernel}
\end{equation}
where $[\,\cdot\,]_{(h,l)}$ selects the output component assigned to that head-layer pair and $w_{\lambda}$ is a positive decay envelope. In this work, we use $w_{\lambda}(\xi)=\lambda^{-|\xi|}$, with a single learnable parameter $\lambda>1$ shared across axes, heads and layers. This envelope introduces a locality bias by attenuating the coordinate-network outputs at larger separations. Evaluating the kernel on pairwise relative coordinates yields the discrete axial matrices used to implement the integrals. On a periodic axis the matrix is circulant; on a non-periodic axis the kernel is truncated at the domain boundary.

Within each layer, the incoming field $\bm{v}^{(l)}$ is first projected into $H$ heads,
\begin{equation}
[\bm{v}_1^{(l)},\ldots,\bm{v}_H^{(l)}]
=
\mathrm{Linear}(\bm{v}^{(l)}).
\end{equation}
Each head is mixed independently by the axial integral operators. In three dimensions,
\begin{equation}
\bm{z}_x^{(l,h)}(x,y,z)
=
\int_{\Omega_x}
\mathcal{K}_{x,h}^{(l)}(x-x')
\bm{v}_h^{(l)}(x',y,z)
\,\mathrm{d}x',
\end{equation}
\begin{equation}
\bm{z}_y^{(l,h)}(x,y,z)
=
\int_{\Omega_y}
\mathcal{K}_{y,h}^{(l)}(y-y')
\bm{v}_h^{(l)}(x,y',z)
\,\mathrm{d}y',
\end{equation}
\begin{equation}
\bm{z}_z^{(l,h)}(x,y,z)
=
\int_{\Omega_z}
\mathcal{K}_{z,h}^{(l)}(z-z')
\bm{v}_h^{(l)}(x,y,z')
\,\mathrm{d}z'.
\end{equation}
In $d$ dimensions the same integral is applied along each axis, leaving the remaining coordinates unchanged, which produces $dH$ spatial bases per layer. These bases are concatenated and passed through a pointwise MLP; a residual connection yields the next-layer state,
\begin{equation}
\bm{z}^{(l)}
=
\mathrm{Concat}
(
\bm{z}_x^{(l,1)},\bm{z}_y^{(l,1)},\bm{z}_z^{(l,1)},\cdots,
\bm{z}_x^{(l,H)},\bm{z}_y^{(l,H)},\bm{z}_z^{(l,H)}
),
\end{equation}
\begin{equation}
\bm{v}^{(l+1)}
=
\bm{v}^{(l)}
+
\mathrm{MLP}
\left(
\bm{z}^{(l)}
\right).
\end{equation}
The axial integrals therefore play the role of the linear operators in equation~\eqref{eq:factorization}, and the pointwise MLP plays the role of $\mathcal{N}$.

\subsection*{Expressivity and inductive bias of the decoupled factorization}

Compared with the general evolution law in equation~\eqref{eq:general}, DNO imposes two structural restrictions: the linear spatial stage is input independent and decomposed into one-dimensional axial integral operators, and all nonlinearity acts pointwise. These restrictions are the intended source of the inductive bias, but they raise three questions. First, can axis-wise operators represent the multidimensional spatial operators that appear in the governing equations, such as the Laplacian or mixed derivatives? Second, does separating input-independent spatial mixing from a pointwise nonlinearity restrict the class of evolution operators that can be approximated? Third, if it does not, what exactly does the architecture exclude? We address these questions for the single-step map $\mathcal{G}_{\Delta t}$ on a periodic domain $\mathbb{T}^d$, with proofs in Supplementary Section~A.

On a uniform grid, an axial integral operator along axis $\alpha$ is a Toeplitz matrix, which is circulant on a periodic axis. We call a linear operator \emph{translation-structured} if it is a finite sum of Kronecker products of such one-dimensional matrices, that is, a $d$-dimensional discrete convolution; its \emph{separation rank} is the minimum number of Kronecker terms required.

\begin{proposition}[Axial completeness]
\label{prop:axial}
On a periodic domain, the linear part of every DNO with affine pointwise maps is translation-structured. Conversely, given coordinate networks expressive enough to interpolate the required kernel values, any translation-structured operator of separation rank $r$ is realized exactly by a DNO with $d$ layers and $r$ heads. Constant-coefficient differential operators of order $p$ have separation rank at most $\binom{p+d-1}{d-1}$; in particular, the Laplacian requires at most $d$ heads.
\end{proposition}

Proposition~\ref{prop:axial} answers the first question. A single layer applies one-dimensional operators along each axis, but stacking layers composes them across axes, so $d$ layers suffice to realize any multidimensional convolution: a mixed derivative such as $\partial_x\partial_y$ has separation rank one and is realized by a single head across two layers. The number of heads required is set by the separation rank of the target operator rather than by the grid resolution. The axial restriction therefore retains the differential operators that motivated equation~\eqref{eq:factorization}, while each head is parameterized by $d$ one-dimensional kernels instead of one $d$-dimensional kernel.

\begin{proposition}[Universality]
\label{prop:universal}
On $\mathbb{T}^d$, any continuous translation-equivariant operator on a compact shift-invariant set of functions can be approximated by a DNO to arbitrary accuracy in the sup norm.
\end{proposition}

Proposition~\ref{prop:universal} answers the second question: confining all nonlinearity to a pointwise map acting on input-independent spatial bases does not reduce approximation power within the translation-equivariant class. The construction mirrors equation~\eqref{eq:factorization}: the axial operators extract, at every point, a finite set of local averages of the shifted state, and a single pointwise network maps these features to the local update.

\begin{proposition}[Equivariance characterization]
\label{prop:equivariance}
Every DNO on $\mathbb{T}^d$ is exactly translation equivariant. Together with Proposition~\ref{prop:universal}, the closure of the DNO hypothesis class on any shift-invariant compact set is precisely the set of continuous translation-equivariant operators.
\end{proposition}

Proposition~\ref{prop:equivariance} answers the third question: translation equivariance is the only constraint the factorization places on the operators DNO can approximate. This symmetry is the formal counterpart of the assumption in equation~\eqref{eq:factorization} that $\mathcal{N}$ does not depend explicitly on $\bm{x}$, so that the same local evolution law applies at every point. For spatially homogeneous dynamics on a periodic domain, $\mathcal{G}_{\Delta t}$ is itself translation equivariant and lies in the closure of the hypothesis class. Because the same map is applied at every grid point, each training snapshot constrains the learned operator at all spatial locations simultaneously, which offers one structural explanation for the data efficiency observed in Results.

These results are stated for spatially homogeneous dynamics on fully periodic domains, on which continuous translation symmetry is exact. In Kolmogorov flow, the periodic forcing $f(y)=-n\cos(ny)$ reduces translation symmetry along $y$ to discrete shifts by multiples of $2\pi/n$, although the vorticity field on the attractor carries the spatial phase of the forcing, so a translation-equivariant operator can still predict the evolution accurately without coordinate inputs. In Rayleigh–B\'{e}nard convection and Rayleigh–Taylor turbulence, the domain is periodic in the horizontal directions and bounded by walls in the wall-normal direction. Along the bounded axis, the axial kernels are truncated at the domain boundary, which relaxes the equivariance constraint so that the learned operator can account for the presence of the walls. Within the translation-equivariant class, the factorization places no further restriction on the operators that DNO can approximate.

\subsection*{Numerical experiments and datasets}

\noindent\textbf{Kolmogorov flow.}
The Kolmogorov flow dataset is based on the two-dimensional incompressible Navier–Stokes equations in vorticity form on the periodic domain $[0,2\pi]^2$, 
\begin{equation}
\begin{aligned}
\partial_t \omega + \bm{u}\cdot\nabla\omega &= \frac{1}{\mathrm{Re}}\,\nabla^2\omega - \gamma\omega + f,\\
\nabla\cdot\bm{u}&=0,
\end{aligned}
\label{eq:kolmogorov}
\end{equation}
where $\bm{u}=(u_x,u_y)$ is the velocity, $\omega=\partial_x u_y-\partial_y u_x$ is the vorticity, $\mathrm{Re}$ is the Reynolds number, $\gamma$ is the linear damping coefficient and $f$ is an external forcing. We set $\mathrm{Re}=1{,}000$, $\gamma=0.1$ and $f=-n\cos(ny)$ with $n=8$. Reference trajectories were computed with a pseudo-spectral solver on a $2048\times2048$ grid with a time step of $10^{-4}$ and downsampled to $128\times128$. Each trajectory spans 10 time units and contains 320 uniformly spaced snapshots, $1/32$ time units apart. Training uses one to five trajectories; testing uses 20 held-out trajectories. Because these test trajectories correspond to unseen initial-condition realizations drawn from the same distribution as the training data, this setup assesses in-distribution generalization.

\noindent\textbf{Rayleigh–B\'{e}nard convection.}
The Rayleigh–B\'{e}nard dataset from The Well~\cite{ohana2024well} is based on the two-dimensional incompressible Boussinesq equations on the domain $[0,4]\times[0,1]$,
\begin{equation}
\begin{aligned}
\partial_t b - \kappa\,\nabla^2 b &= -\bm{u}\cdot\nabla b,\\
\partial_t \bm{u} - \nu\,\nabla^2 \bm{u} + \nabla p &= b\,\hat{\bm{e}}_y - \bm{u}\cdot\nabla\bm{u},
\end{aligned}
\label{eq:boussinesq}
\end{equation}
where $b$ is buoyancy, $p$ is pressure, and $\nu$ and $\kappa$ are the kinematic viscosity and buoyancy diffusivity. The lateral boundaries are periodic and the top and bottom walls are no-slip with fixed temperature. We use the trajectories at $\mathrm{Ra}=10^{8}$ and $\mathrm{Pr}=2$, provided on a uniform $512\times128$ grid with 200 snapshots spaced by $0.25$. The initial buoyancy is $b(x,y,0)=(1-y)\delta b_0+y(1-y)\epsilon$, where $\epsilon$ is Gaussian white noise of amplitude $\sim10^{-3}$; we recover $\delta b_0$ from each initial field. Training uses one trajectory at each of $\delta b_0=0.4$ and $0.8$; evaluation uses independent perturbation realizations at $\delta b_0=0.4$ and $0.8$ (in-distribution), $0.6$ (interpolation) and $0.2$, $1.0$ (extrapolation).

\noindent\textbf{Rayleigh–Taylor turbulence.}
The Rayleigh–Taylor dataset from The Well~\cite{ohana2024well} is based on the variable-density incompressible equations on the unit cube $[0,1]^3$,
\begin{equation}
\begin{aligned}
\partial_t\rho + \nabla\!\cdot\!(\rho\,\bm{u})&=0,\\
\partial_t(\rho\,\bm{u})+\nabla\!\cdot\!(\rho\,\bm{u}\otimes\bm{u})&=-\nabla p+\nabla\!\cdot\!\bm{\tau}+\rho\,\bm{g},\\
\nabla\!\cdot\!\bm{u}&=-\kappa\nabla\!\cdot\!\left(\frac{\nabla\rho}{\rho}\right).
\end{aligned}
\label{eq:rt}
\end{equation}
where $\rho$ is density, $\bm{u}$ is velocity, $p$ is pressure, $\bm{g}$ is gravity, $\kappa$ is the molecular diffusivity and $\bm{\tau}=\rho\nu(\nabla\bm{u}+(\nabla\bm{u})^T-\tfrac{2}{3}(\nabla\!\cdot\!\bm{u})\bm{I})$ is the viscous stress. The lateral boundaries are periodic and the top and bottom walls are free-slip. We use the trajectories at $\mathrm{At}=1/4$, provided on a uniform $128^3$ grid with 119 snapshots spaced by approximately $0.5$. Each trajectory spans approximately 59 time units. The initial interface displacement has a log-normal horizontal energy spectrum,
\begin{equation}
A(k)=\frac{1}{k\,\sigma\sqrt{2\pi}}\exp\!\left(-\frac{\ln^{2}(k/\mu)}{2\sigma^2}\right),\qquad k=\sqrt{k_x^2+k_y^2},
\label{eq:rtspectrum}
\end{equation}
where $k$ is the horizontal wavenumber, $\mu$ is the central wavenumber in units of the inverse box length and $\sigma$ is its logarithmic width.

To characterize the initial perturbations, we extract the interface displacement $\eta(x,y)$ by locating, at each $(x,y)$, the height at which the initial density equals $(\rho_{\min}+\rho_{\max})/2$. Its horizontal energy spectrum is $E_\eta(k)=(n_x n_y)^{-2}\sum_{\operatorname{nint}(|\mathbf{k}|)=k}|\widehat{\eta}_{\mathbf{k}}|^2$, where $\widehat{\eta}_{\mathbf{k}}$ denotes the discrete Fourier transform, $\operatorname{nint}$ denotes rounding to the nearest integer and $k=1,\ldots,n_x/2$. The spectral mean wavenumber and coefficient of variation are
\begin{equation}
k_{\mathrm{mean}}
=
\frac{\sum_k k\,E_\eta(k)}{\sum_k E_\eta(k)},
\qquad
\mathrm{CV}
=
\frac{1}{k_{\mathrm{mean}}}
\sqrt{\frac{\sum_k(k-k_{\mathrm{mean}})^2 E_\eta(k)}{\sum_k E_\eta(k)}}.
\label{eq:kmean}
\end{equation}
These statistics divide the trajectories into high-$k_{\mathrm{mean}}$ ($k_{\mathrm{mean}}\approx11$–16), intermediate-$k_{\mathrm{mean}}$ ($k_{\mathrm{mean}}\approx3$–4) and low-$k_{\mathrm{mean}}$ ($k_{\mathrm{mean}}\approx1$–2) tiers (Fig.~\ref{fig:4}a). We use one high-wavenumber trajectory for training and 12 trajectories across the three tiers for testing. This setup assesses spectral out-of-distribution transfer.

\subsection*{Training protocol}

All models are trained on the single-step map $\bm{u}(t)\mapsto\bm{u}(t+\Delta t)$. For Kolmogorov flow and Rayleigh–Taylor turbulence, $\Delta t$ equals the spacing between consecutive stored snapshots: $1/32$ and approximately $0.5$, respectively. For Rayleigh–B\'{e}nard convection, snapshots are stored $0.25$ time units apart and the training target is the state two snapshots ahead, so $\Delta t=0.5$. The loss is the relative $L^2$ error $\lVert\widehat{\bm u}(t+\Delta t)-\bm u(t+\Delta t)\rVert_{2}/\lVert\bm u(t+\Delta t)\rVert_{2}$ between the prediction $\widehat{\bm u}(t+\Delta t)$ and the reference $\bm u(t+\Delta t)$. Every field is normalized to zero mean and unit variance using statistics computed on the training set, and predictions are denormalized with the same statistics before evaluation. Optimization uses Adam~\cite{kingma2015adam} with an initial learning rate of $10^{-3}$, except where noted in Supplementary Section~B, and a step-decay schedule that multiplies the learning rate by $0.7$ every $S$ optimizer steps, where $S$ is system-specific. The batch size is 2 for the two-dimensional systems and 1 for the three-dimensional system.

Training runs for a fixed wall-clock budget on a single NVIDIA A100 (40\,GB) GPU, 5~hours for Kolmogorov flow and 10~hours for Rayleigh–B\'{e}nard convection and Rayleigh–Taylor turbulence, and the checkpoint with the lowest training loss is retained for evaluation. Fixing the wall-clock budget rather than the number of epochs equalizes the training time available on identical hardware to architectures with different per-step cost; the number of optimizer steps completed therefore differs between architectures. Baseline hyperparameters follow the settings recommended in the respective publications~\cite{li2021fourier,tran2023factorized,li2023factformer,ronneberger2015unet}, with the layer width and, for the spectral architectures, the number of retained modes then adjusted so that the peak GPU memory matches that of DNO. Further details on the network architectures, model configurations and training protocols are provided in Supplementary Section~B.

\subsection*{Evaluation protocol and physical diagnostics}

For each test trajectory, we initialize the model with a reference state and apply the learned one-step operator recursively, feeding each prediction back as the next input. Rollout step $k$ denotes the state after $k$ applications of this operator. We evaluate 59 predicted steps for Kolmogorov flow (reporting errors at steps 1, 10 and 50), 50 predicted steps for Rayleigh–B\'{e}nard convection, and 90 predicted steps for Rayleigh–Taylor turbulence. At each rollout step, the relative $L^2$ error compares the predicted state with the reference at the same time, using the norm ratio defined in the training protocol after denormalization. For Kolmogorov flow, we report the mean error over 20 held-out trajectories and the interquartile range in the one-step comparison. For Rayleigh–B\'{e}nard convection, we report the error separately for the held-out trajectory at each buoyancy amplitude. For Rayleigh–Taylor turbulence, we report the error at rollout step 20 for each of the 12 test trajectories, visualize the density interface $\rho=0.8$ at rollout step 45 and compare vertical density cross-sections at rollout step 90 for Traj.~3 in the ablation study. The physical diagnostics below are also computed from denormalized fields.

\noindent\textbf{Kolmogorov flow.}
The enstrophy is
\begin{equation}
\mathcal{Z}(t)
=
\tfrac12\langle\omega^2\rangle
=
\frac{1}{2n_x n_y}\sum_{i,j}\omega(x_i,y_j,t)^2.
\label{eq:enstrophy}
\end{equation}
The kinetic-energy spectrum is obtained by first recovering the velocity from the vorticity via a spectral Poisson solve, $\widehat{\psi}_{\mathbf{k}}=\widehat{\omega}_{\mathbf{k}}/|\mathbf{k}|^2$ for $\mathbf{k}\neq0$ (with $\widehat{\psi}_{\mathbf{0}}=0$), $\widehat{u}_{\mathbf{k}}=i k_y\widehat{\psi}_{\mathbf{k}}$ and $\widehat{v}_{\mathbf{k}}=-i k_x\widehat{\psi}_{\mathbf{k}}$, and then summing the Fourier energy in integer wavenumber shells,
\begin{equation}
E(k)
=
\sum_{\operatorname{nint}(|\mathbf{k}|)=k}
\frac{1}{2(n_x n_y)^2}
\bigl(|\widehat{u}_{\mathbf{k}}|^2+|\widehat{v}_{\mathbf{k}}|^2\bigr),
\qquad
k=1,\ldots,n_x/2,
\label{eq:kespec}
\end{equation}
where $\operatorname{nint}$ denotes rounding to the nearest integer.

\noindent\textbf{Rayleigh--B\'{e}nard convection.}
The horizontally averaged buoyancy at wall-normal location $y$ is
\begin{equation}
\langle b\rangle_x(y)
=
\frac{1}{n_x}\sum_{i=1}^{n_x}b(x_i,y).
\label{eq:buoyprofile}
\end{equation}

\noindent\textbf{Rayleigh--Taylor turbulence.}
Concentration is obtained by min--max rescaling of density, $c=(\rho-\rho_{\min})/(\rho_{\max}-\rho_{\min})$, using the reference extrema for both fields. Let $\bar c(z,t)$ denote its horizontal average. The mixing-layer thickness is
\begin{equation}
W(t)
=
\sum_{m=0}^{n_z-1}4\,\bar c(z_m,t)\bigl(1-\bar c(z_m,t)\bigr)\,\Delta z,
\qquad
\Delta z=1/n_z.
\label{eq:mixing}
\end{equation}
To quantify how well a model distinguishes different trajectories at the end of the rollout, we use the coefficient of determination of $W$ across the $N=12$ test trajectories at the final rollout step $t_{\mathrm{end}}$ (step 90),
\begin{equation}
R^2
=
1-
\frac{\sum_{j=1}^{N}(\widehat{W}_j-W_j)^2}{\sum_{j=1}^{N}(W_j-\bar W)^2},
\label{eq:r2}
\end{equation}
where $W_j$ and $\widehat{W}_j$ are the reference and predicted values of $W(t_{\mathrm{end}})$ for trajectory $j$, and $\bar W$ is the mean of the reference values.

The mixing ratio and the mean squared scalar gradient are computed from the full three-dimensional concentration field,
\begin{equation}
\Theta(t)
=
\frac{\langle c(1-c)\rangle_V}{\bigl\langle\bar c(1-\bar c)\bigr\rangle_z},
\qquad
G_c(t)
=
\bigl\langle|\nabla c|^2\bigr\rangle_V,
\label{eq:theta}
\end{equation}
where $\langle\cdot\rangle_V$ and $\langle\cdot\rangle_z$ denote averages over the volume and over the wall-normal direction. $\Theta$ equals one when the fluids are uniformly mixed in each horizontal plane and decreases as unmixed structures develop within the layer. Gradients are evaluated with second-order central differences in the interior and second-order one-sided differences at the boundaries. Predicted densities are not clipped before computing $c$.

The horizontal kinetic-energy spectrum $E(k)$ is computed from the two horizontal velocity components after subtracting the plane mean and averaged over the wall-normal direction, for $k=1,\ldots,64$. To compare spectral shapes between trajectories, we normalize the spectrum of trajectory $i$ as $p_i(k)=E_i(k)/\sum_{k'}E_i(k')$ and define the Hellinger distance between trajectories $i$ and $j$ as
\begin{equation}
H_{ij}
=
\frac{1}{\sqrt{2}}
\Bigl(\sum_{k=1}^{64}\bigl(\sqrt{p_i(k)}-\sqrt{p_j(k)}\bigr)^2\Bigr)^{1/2},
\label{eq:hellinger}
\end{equation}
which lies between 0 for identical spectral shapes and 1 for spectra without overlap. The distance matrices are computed separately for the reference and for each model at rollout steps 20, 50 and 90, and the mean pairwise distance is the average of $H_{ij}$ over all 66 pairs $i<j$.

\noindent\textbf{Ablation protocol and kernel diagnostics.}
All Rayleigh--Taylor ablation variants follow the same architecture, single-trajectory dataset and 10-hour training budget as DNO, differing only in how the axial kernel matrices $K_{\alpha,h}^{(l)}$ are parameterized (Supplementary Section~D). Kernel diagnostics are computed from the discrete vertical ($z$-axis) kernel matrices $K_{z,h}^{(l)}\in\mathbb{R}^{n_z\times n_z}$ ($n_z=128$), with entries $\mathcal{K}_{ij}$, across all $LH=50$ layer--head pairs. With centre row $i_0=n_z/2$ (zero-indexed), the centre-row profile is $\mathcal{K}(\xi)=\mathcal{K}_{i_0,i_0-\xi}$ (sign-aligned to have a positive central or peak entry), and $|\hat{\mathcal{K}}(k_z)|$ ($k_z=1,\ldots,n_z/2$) is its one-dimensional discrete Fourier transform magnitude. The distance-averaged kernel magnitude at separation $d=|\xi|\in\{0,\ldots,n_z-1\}$ is
\begin{equation}
\overline{|\mathcal{K}_{ij}|}(d)
=
\frac{1}{|\{(i,j):|i-j|=d\}|}
\sum_{|i-j|=d}|\mathcal{K}_{ij}|.
\label{eq:kernelmag}
\end{equation}
Each of $\mathcal{K}(\xi)$, $|\hat{\mathcal{K}}(k_z)|$ and $\overline{|\mathcal{K}_{ij}|}(d)$ is peak-normalized per layer--head pair (with $|\hat{\mathcal{K}}(k_z)|$ normalized over all non-negative wavenumbers). The effective receptive-field radius $R_{90}$ is the smallest integer $R$ (in grid cells) satisfying
\begin{equation}
\frac{\sum_{|i_0-j|\le R}|\mathcal{K}_{i_0 j}|}{\sum_{j=0}^{n_z-1}|\mathcal{K}_{i_0 j}|}
\ge 0.9.
\label{eq:r90}
\end{equation}

\section*{Data availability}
The Rayleigh--B\'{e}nard convection and Rayleigh--Taylor turbulence datasets are publicly available from The Well~\cite{ohana2024well}, and the Kolmogorov flow data are generated as described in Methods. The scripts and instructions for data processing will be available on GitHub at \textcolor{blue}{\url{https://github.com/huiyu-2002/DNO}} upon publication.

\section*{Code availability}
The source code for DNO is publicly available on GitHub at \textcolor{blue}{\url{https://github.com/huiyu-2002/DNO}}.


\bibliography{sn-bibliography}









\section*{Acknowledgements}
This work was supported by the National Natural Science Foundation of China (NSFC) (Grant No. 12588301); the NSFC Excellence Research Group Program for `Multiscale Problems in Nonlinear Mechanics' (No. 12588201); the Shenzhen Science and Technology Program (Grant No. SYSPG20241211173725008); and the Department of Science and Technology of Guangdong Province (Grant Nos. 2019B21203001, 2020B1212030001 and 2023B1212060001). Additional support was provided by the Center for Computational Science and Engineering of Southern University of Science and Technology.

\section*{Author contributions}
J.W. and Y.C. supervised the project. H.Y. conceived the idea, designed the method, carried out the numerical simulations and experiments. H.Y. and Z.Y. contributed to the theoretical analysis. H.Y. and Z.Y. wrote the manuscript. J.W. acquired the funding and provided the computational resources. All authors discussed the results and assisted during the preparation of the article.

\section*{Competing interests}
The authors declare no competing interests.

\end{document}



\maketitle

\tableofcontents
\newpage

\section{Theoretical analysis of the decoupled factorization}
\label{sec:theory}

This section analyses the factorization of each DNO layer into an input-independent linear spatial stage and a pointwise nonlinear stage, the restriction of the linear stage to axis-wise integral operators, and the generation of every kernel by an axis-specific coordinate network of fixed finite parameter count.
Section~\ref{sec:theory-axial} identifies the linear operators realized by the axial stage.
Section~\ref{sec:theory-universal} proves that the factorization is universal for continuous translation-equivariant operators, and that equivariance is necessary as well as sufficient.

All statements concern the single-step map $\bm u_t\mapsto\bm u_{t+\Delta t}$; none controls rollout accumulation.
The analysis uses the architecture of the Methods with no auxiliary components.
Theorems, lemmas, propositions, corollaries, definitions and remarks share one counter (S1, S2, \dots); assumptions are numbered A1, A2, \dots.
Propositions~1--3 of the Methods summarize the results proved here.

\subsection{Setting, notation and assumptions}
\label{sec:theory-setting}

Table~\ref{tab:notation} collects the symbols used throughout this section.

\begin{table}[htbp]
\centering
\caption{\textbf{Notation used in the theoretical analysis.}}
\label{tab:notation}
\small
\begin{tabularx}{\textwidth}{@{}l>{\raggedright\arraybackslash}X@{}}
\toprule
Symbol & Meaning \\
\midrule
$d$, $d_u$ & spatial dimension and physical channels \\
$L$, $H$, $c$ & layers, heads and latent channels \\
$\Omega$, $\Omega_\alpha$, $a_\alpha$ & domain, its $\alpha$th factor and that factor's length \\
$N_\alpha$ & grid points along axis $\alpha$ \\
$D_\alpha$ & displacements along axis $\alpha$, on which the kernels of that axis are defined \\
$\Kop_\alpha[k]$ & axial integral operator along axis $\alpha$ with kernel $k$ (Definition~\ref{def:axial}) \\
$\mathcal{K}^{(l)}_{\alpha,h}$ & kernel of layer $l$, axis $\alpha$, head $h$ (Definition~\ref{def:kernel}) \\
$\mathrm{MLP}_{\theta_\alpha}$, $w_\lambda$, $\vartheta_K$ & axis-specific coordinate networks, envelope, and their joint parameters \\
$B$, $\Lambda$ & bounds on the generator parameter norm and on pointwise Lipschitz constants \\
$P$, $Q$, $W^{(l)}$, $\Psi^{(l)}$ & lifting, projection, channel mixing, and the pointwise map of layer $l$ \\
$\mathcal{G}$, $\hat{\mathcal{G}}$ & target single-step evolution operator; map realized by the network \\
$\tau_{\bm a}$ & translation by $\bm a$, $\tau_{\bm a}u(\cdot)=u(\cdot-\bm a)$ \\
$\mathcal{T}$, $\sepr(T)$ & translation-structured operators; separation rank (Definition~\ref{def:sepr}) \\
\bottomrule
\end{tabularx}
\end{table}

\paragraph{Domain and function spaces.}
Let $\Omega=\prod_{\alpha=1}^{d}\Omega_\alpha$ with $\Omega_\alpha=[0,a_\alpha]$, and write $a=\max_\alpha a_\alpha$.
Displacements along axis $\alpha$ range over $D_\alpha=[-a_\alpha,a_\alpha]$.
States lie in $C(\Omega;\R^{c})$ with $\norm{v}_\infty=\sup_{\bm x\in\Omega}|v(\bm x)|$; the $L^2$ inner product on $\Omega$ is used where indicated.
On a periodic axis, $\Omega_\alpha$ is identified with the circle of circumference $a_\alpha$, and $\Omega=\T^d$ when all axes are periodic.
The uniform grid has $N_\alpha$ points along axis $\alpha$.

\paragraph{The DNO map.}
A DNO with $L$ layers, $H$ heads and $c$ latent channels maps an input $\bm u_t$ to $\hat{\mathcal{G}}(\bm u_t)=Q\bm v^{(L)}$, where $\bm v^{(0)}=P\bm u_t$, the maps $P$ and $Q$ are pointwise affine lifting and projection, and layer $l=0,\dots,L-1$ acts as
\begin{equation}
\label{eq:dno-layer}
[\bm v_1^{(l)},\dots,\bm v_H^{(l)}]=W^{(l)}\bm v^{(l)},\qquad
\bm z^{(l)}=\mathrm{Concat}_{\alpha,h}\bigl(\Kop_\alpha[\mathcal{K}^{(l)}_{\alpha,h}]\,\bm v^{(l)}_h\bigr),\qquad
\bm v^{(l+1)}=\bm v^{(l)}+\Psi^{(l)}\bigl(\bm z^{(l)}\bigr),
\end{equation}
with $\Psi^{(l)}$ acting pointwise in $\bm z^{(l)}$.

\begin{sdef}[Axial integral operator]
\label{def:axial}
For a continuous kernel $k:D_\alpha\to\R$ and $v\in C(\Omega)$,
\begin{equation}
\bigl(\Kop_\alpha[k]\,v\bigr)(\bm x)
=\int_{\Omega_\alpha} k(x_\alpha-s)\,
v(x_1,\dots,x_{\alpha-1},s,x_{\alpha+1},\dots,x_d)\,\mathrm{d}s .
\end{equation}
The operator integrates along the line through $\bm x$ parallel to $\bm e_\alpha$ and acts as the identity in the remaining $d-1$ coordinates.
\end{sdef}

\begin{sdef}[Coordinate-generated kernel family]
\label{def:kernel}
For each axis $\alpha$, let $\mathrm{MLP}_{\theta_\alpha}:D_\alpha\to\R^{HL}$ be an axis-specific coordinate network and let $w_\lambda:\R\to(0,1]$ be a continuous envelope with scalar parameter $\lambda$, shared across axes. The kernel of head $h$, axis $\alpha$ and layer $l$ is
\begin{equation}
\label{eq:kernel-param}
\mathcal{K}^{(l)}_{\alpha,h}(\xi)=\bigl[\mathrm{MLP}_{\theta_\alpha}(\xi)\bigr]_{(h,l)}\,w_\lambda(\xi),
\qquad \xi\in D_\alpha .
\end{equation}
Write $\vartheta_K=(\{\theta_\alpha\}_{\alpha=1}^{d},\lambda)$ for the joint parameters; their number is fixed in advance and does not grow with the grid.
In the implementation, $w_\lambda(\xi)=\lambda^{-|\xi|}$ with one learnable scalar $\lambda>1$.
The decaying envelope reflects the locality bias: nearby spatial states typically have a stronger influence than distant ones.
The theoretical results below only require $w_\lambda$ to be continuous and bounded away from zero on each compact $D_\alpha$; hence the envelope does not restrict the approximation class, since a coordinate network can compensate for it when representing any continuous target kernel.
\end{sdef}

\begin{sass}[Geometry]
\label{ass:geom}
$\Omega$ is a bounded rectangle; each axis is either periodic or non-periodic with zero extension outside $\Omega_\alpha$.
\end{sass}

\begin{sass}[Kernel generator]
\label{ass:coord}
$\mathrm{MLP}_{\theta_\alpha}$ has fixed depth and widths and a continuous non-polynomial $1$-Lipschitz activation for every axis $\alpha$.
The generator parameters satisfy $\norm{\vartheta_K}\le B$, so the network outputs are bounded on each compact set $D_\alpha$ by a constant depending only on $B$, and the envelope is bounded above by one and away from zero on every $D_\alpha$.
\end{sass}

\begin{sass}[Pointwise networks]
\label{ass:pointwise}
Each $\Psi^{(l)}$ is a feedforward network with continuous non-polynomial activation, acting pointwise in $\bm z^{(l)}$, with $\Psi^{(l)}(\bm 0)=\bm 0$ and Lipschitz constant at most $\Lambda$ on the relevant bounded feature set.
The activation admits the identity $t=\sigma(t)-\sigma(-t)$, as holds for ReLU and for any positively homogeneous activation.
\end{sass}

\subsection{Preliminary lemmas}
\label{sec:theory-lemmas}

\begin{slem}[Boundedness of the axial stage]
\label{lem:bounded}
For $k\in C(D_\alpha)$,
\begin{equation}
\opnorm{\Kop_\alpha[k]}\;\le\;\norm{k}_{L^1(D_\alpha)}\;\le\;2a_\alpha\norm{k}_\infty,
\end{equation}
both as an operator on $L^2(\Omega)$ and as an operator on $C(\Omega)$.
\end{slem}

\begin{proof}
Write $\bm x_{-\alpha}$ for all coordinates except $x_\alpha$.
For fixed $\bm x_{-\alpha}$, define the one-dimensional slice
\[
v_{\bm x_{-\alpha}}(s)
=
v(x_1,\dots,x_{\alpha-1},s,x_{\alpha+1},\dots,x_d).
\]
Then the axial operator acts on this slice as a one-dimensional convolution:
\[
\bigl(\Kop_\alpha[k]v\bigr)(x_\alpha,\bm x_{-\alpha})
=
\int_{\Omega_\alpha} k(x_\alpha-s)v_{\bm x_{-\alpha}}(s)\,ds .
\]

First consider the $C(\Omega)$ norm. For every $\bm x\in\Omega$,
\[
\begin{aligned}
\left|\bigl(\Kop_\alpha[k]v\bigr)(\bm x)\right|
&\le
\int_{\Omega_\alpha}
|k(x_\alpha-s)|\,|v_{\bm x_{-\alpha}}(s)|\,ds  \\
&\le
\|v\|_\infty
\int_{\Omega_\alpha}|k(x_\alpha-s)|\,ds .
\end{aligned}
\]
With the change of variables $\Delta=x_\alpha-s$,
\[
\int_{\Omega_\alpha}|k(x_\alpha-s)|\,ds
=
\int_{x_\alpha-\Omega_\alpha}|k(\Delta)|\,d\Delta
\le
\int_{D_\alpha}|k(\Delta)|\,d\Delta
=
\|k\|_{L^1(D_\alpha)},
\]
because $x_\alpha-\Omega_\alpha\subset D_\alpha=[-a_\alpha,a_\alpha]$.
Therefore, 
\[
\begin{aligned}
\left|\bigl(\Kop_\alpha[k]v\bigr)(\bm x)\right| \le \|k\|_{L^1(D_\alpha)} \|v\|_\infty .
\end{aligned}
\]
Taking the supremum over $\bm x$ gives
\[
\|\Kop_\alpha[k]v\|_\infty
\le
\|k\|_{L^1(D_\alpha)}\|v\|_\infty .
\]
Hence $\|\Kop_\alpha[k]\|_{\mathrm{op}}\le \|k\|_{L^1(D_\alpha)}$ on $C(\Omega)$.

Next consider the $L^2(\Omega)$ norm. For each fixed $\bm x_{-\alpha}$, Young's
inequality in one dimension gives
\[
\|\Kop_\alpha[k]v(\cdot,\bm x_{-\alpha})\|_{L^2(\Omega_\alpha)}
\le
\|k\|_{L^1(D_\alpha)}
\|v(\cdot,\bm x_{-\alpha})\|_{L^2(\Omega_\alpha)} .
\]
Squaring this inequality and integrating over the remaining coordinates yields
\[
\begin{aligned}
\|\Kop_\alpha[k]v\|_{L^2(\Omega)}^2
&=
\int_{\Omega_{-\alpha}}
\|\Kop_\alpha[k]v(\cdot,\bm x_{-\alpha})\|_{L^2(\Omega_\alpha)}^2
\,d\bm x_{-\alpha} \\
&\le
\|k\|_{L^1(D_\alpha)}^2
\int_{\Omega_{-\alpha}}
\|v(\cdot,\bm x_{-\alpha})\|_{L^2(\Omega_\alpha)}^2
\,d\bm x_{-\alpha} \\
&=
\|k\|_{L^1(D_\alpha)}^2
\|v\|_{L^2(\Omega)}^2 .
\end{aligned}
\]
Therefore
\[
\|\Kop_\alpha[k]\|_{\mathrm{op}}
\le
\|k\|_{L^1(D_\alpha)}
\]
also as an operator on $L^2(\Omega)$.

Finally, since $D_\alpha=[-a_\alpha,a_\alpha]$ has length $2a_\alpha$,
\[
\|k\|_{L^1(D_\alpha)}
=
\int_{D_\alpha}|k(\Delta)|\,d\Delta
\le
2a_\alpha\|k\|_\infty .
\]
Combining the estimates proves the claim.
\end{proof}

\begin{slem}[Stability under kernel perturbation]
\label{lem:stability}
Let $\hat{\mathcal{G}}$ and $\tilde{\mathcal{G}}$ be two DNOs that share all pointwise components and differ only in their kernels, with
$\max_{(l,\alpha,h)}\norm{\mathcal{K}^{(l)}_{\alpha,h}-\tilde{\mathcal{K}}^{(l)}_{\alpha,h}}_\infty\le\eta$.
Then, for every $\rho>0$,
\begin{equation}
\sup_{\norm{u}_\infty\le\rho}\norm{\hat{\mathcal{G}}(u)-\tilde{\mathcal{G}}(u)}_\infty
\;\le\; C\,\eta,\qquad
C=C\bigl(\Lambda,\,L,\,H,\,d,\,a,\,\rho,\,\norm{Q},\norm{P},\{\norm{W^{(l)}}\}\bigr),
\end{equation}
and $C$ does not depend on the grid resolution.
\end{slem}

\begin{proof}
\textit{Step 1.}
By Lemma~\ref{lem:bounded},
\begin{equation}
\norm{k-\tilde k}_{L^1}\le 2a_\alpha\eta
\qquad\Longrightarrow\qquad
\opnorm{\Kop_\alpha[k]-\Kop_\alpha[\tilde k]}\le 2a\eta.
\nonumber
\end{equation}

\textit{Step 2.}
Let $F_l$ denote the $l$th DNO layer,
\[
F_l(\bm v^{(l)})= \bm v^{(l)}+\Psi^{(l)}(\bm z^{(l)}(W^{(l)}\bm v^{(l)})),
\]
where
\[
\bm z^{(l)}=
\operatorname{Concat}_{\alpha,h}
\left(
\Kop_\alpha[k^{(l)}_{\alpha,h}]\bm v_h^{(l)}
\right).
\]
For two inputs $\bm v^{(l)},\tilde{\bm v^{(l)}}$ in the relevant bounded set, the residual form gives
\[
\begin{aligned}
\|F_l(\bm v^{(l)})-F_l(\tilde{\bm v^{(l)}})\|_\infty
&\le
\|\bm v^{(l)}-\tilde{\bm v^{(l)}}\|_\infty
+
\|\Psi^{(l)}(\bm z^{(l)}(W^{(l)}\bm v^{(l)}))
-\Psi^{(l)}(\bm z^{(l)}(W^{(l)} \tilde{\bm v^{(l)}}))\|_\infty  \\
&\le
\|\bm v^{(l)}-\tilde{\bm v^{(l)}}\|_\infty
+
\Lambda
\|\bm z^{(l)}(W^{(l)}\bm v^{(l)})
-\bm z^{(l)}(W^{(l)} \tilde{\bm v^{(l)}})\|_\infty  .
\end{aligned}
\]
Moreover, by the definition of $\bm z^{(l)}$ and the operator norms of the axial maps,
\[
\|\bm z^{(l)}(q)-\bm z^{(l)}(\tilde q)\|_\infty
\le
\left(
\sum_{\alpha,h}
\|\Kop_\alpha[k^{(l)}_{\alpha,h}]\|_{\mathrm{op}}^2
\right)^{1/2}
\|q-\tilde q\|_\infty .
\]
Taking $q=W^{(l)}\bm v^{(l)}$ and $\tilde q=W^{(l)}\tilde{\bm v^{(l)}}$ yields
\[
\|\bm z^{(l)}(W^{(l)} \bm v^{(l)})-\bm z^{(l)}(W^{(l)}\tilde{\bm v^{(l)}})\|_\infty
\le
\left(
\sum_{\alpha,h}
\|\Kop_\alpha[k^{(l)}_{\alpha,h}]\|_{\mathrm{op}}^2
\right)^{1/2}
\|W^{(l)}\|
\|\bm v^{(l)}-\tilde{\bm v^{(l)}}\|_\infty .
\]
Therefore $F_l$ is Lipschitz with constant
\[
\Theta_l
\le
1+\Lambda
\left(
\sum_{\alpha,h}
\|\Kop_\alpha[k^{(l)}_{\alpha,h}]\|_{\mathrm{op}}^2
\right)^{1/2}
\|W^{(l)}\|.
\]
By Lemma~\ref{lem:bounded}, each axial operator norm is finite and independent of the grid resolution, so $\Theta_l$ is also finite and resolution-independent.

\textit{Step 3.}
Let $F_l$ and $\tilde F_l$ denote the $l$th layer maps of the two DNOs,
using kernels $k^{(l)}_{\alpha,h}$ and $\tilde k^{(l)}_{\alpha,h}$, respectively.
Let $\bm v ^{(l)}$ and $\tilde{\bm v^{(l)}}$ be the corresponding layer inputs, and set
\[
e_l:=\|\bm v^{(l)}-\tilde{\bm v^{(l)}}\|_\infty .
\]
Since the two networks share the same lifting $P$, we have $e_0=0$.

For each layer,
\[
\begin{aligned}
e_{l+1}
&=
\|F_l(\bm v^{(l)})-\tilde F_l(\tilde{\bm v^{(l)}})\|_\infty \\
&\le
\|F_l(\bm v^{(l)})-F_l(\tilde{\bm  v^{(l)}})\|_\infty
+
\|F_l(\tilde{\bm v^{(l)}})-\tilde F_l(\tilde{\bm v^{(l)}})\|_\infty .
\end{aligned}
\]
The first term is the propagation of the discrepancy already present before
layer $l$, and by Step 2 it is bounded by $\Theta_l e_l$. 
The second term is the error introduced by replacing the kernels in layer $l$ while keeping the same input $\tilde{\bm v^{(l)}}$.
Let $\rho_l$ be a uniform bound for the layer inputs on the ball
$\|u\|_\infty\le \rho$. Then
\[
\|W^{(l)}\tilde{\bm v^{(l)}}\|_\infty
\le
\|W^{(l)}\|\rho_l .
\]
By Step 1, each axial operator perturbation satisfies
\[
\|\Kop_\alpha[k^{(l)}_{\alpha,h}]
-
\Kop_\alpha[\tilde k^{(l)}_{\alpha,h}]\|_{\mathrm{op}}
\le
2a\eta .
\]
Since the axial outputs are concatenated over $dH$ axis--head pairs,
\[
\begin{aligned}
&\|\bm z^{(l)}(W^{(l)}\tilde{\bm v^{(l)}})
-
\tilde{\bm z^{(l)}}(W^{(l)}\tilde{\bm v^{(l)}})\|_\infty  \\
&\qquad\le
(dH)^{1/2}\,2a\eta\,\|W^{(l)}\|\,\rho_l .
\end{aligned}
\]
Using the Lipschitz bound $\Lambda$ for $\Psi^{(l)}$, the new error generated
at layer $l$ is therefore bounded by
\[
\delta_l
:=
\|F_l(\tilde{\bm v^{(l)}})-\tilde F_l(\tilde{\bm v^{(l)}})\|_\infty
\le
\Lambda\,\|W^{(l)}\|\,(dH)^{1/2}\,2a\eta\,\rho_l .
\]
Thus
\[
e_{l+1}\le \Theta_l e_l+\delta_l .
\]

Iterating this recursion gives
\[
e_{L}
\le
\sum_{l=0}^{L-1}
\left(\prod_{m=l+1}^{L-1}\Theta_m\right)\delta_l .
\]
The empty product is interpreted as one. Since each $\delta_l$ is proportional
to $\eta$, we obtain
\[
e_{L}\le C_0\eta ,
\]
where $C_0$ depends only on
$\Lambda,L,H,d,a,\rho,\|P\|,\{\|W^{(l)}\|\}$ and the layer bounds, but not on the
grid resolution. Applying the shared projection $Q$ gives
\[
\|\hat{\mathcal G}(u)-\tilde{\mathcal G}(u)\|_\infty
\le
\|Q\|e_{L}
\le
C\eta .
\]
\end{proof}

\subsection{Completeness of the axial factorization}
\label{sec:theory-axial}

On the uniform grid, an axial integral operator along axis $\alpha$ is the matrix $K_\alpha\in\R^{N_\alpha\times N_\alpha}$ with entries $(K_\alpha)_{ij}=h_\alpha\,k(x_i-x_j)$.
The entries depend on $i-j$ only, so $K_\alpha$ is Toeplitz.
On a periodic axis the displacement is the minimal-image one, and $K_\alpha$ is circulant.
Acting on the full grid, the operator is $I\otimes\cdots\otimes K_\alpha\otimes\cdots\otimes I$.

\begin{sdef}[Translation-structured operators and separation rank]
\label{def:sepr}
Let $\mathcal{T}_\alpha$ denote the space of Toeplitz (respectively circulant) matrices of size $N_\alpha$, and let
\begin{equation}
\mathcal{T}\;=\;\mathrm{span}\Bigl\{\textstyle\bigotimes_{\alpha=1}^{d}K_\alpha
\;:\;K_\alpha\in\mathcal{T}_\alpha\Bigr\}.
\end{equation}
The \emph{separation rank} of $T\in\mathcal{T}$ is
\begin{equation}
\sepr(T)=\min\bigl\{r:\;T=\sum_{j=1}^{r}\bigotimes_{\alpha}K^{(j)}_\alpha,\;
K^{(j)}_\alpha\in\mathcal{T}_\alpha\bigr\}.
\end{equation}
\end{sdef}

An element of $\mathcal{T}$ is a $d$-dimensional discrete convolution, determined by a stencil tensor $S$ indexed by the displacement $\bm p=\bm i-\bm j$, and $\sepr(T)$ equals the canonical polyadic rank of $S$\cite{vanloan2000kronecker}.
For $d=2$, $\sepr(T)=\rank(S)$ with $S$ regarded as a matrix.

\begin{sthm}[Axial completeness]
\label{thm:axial}
Assume~\ref{ass:geom}--\ref{ass:pointwise} and let $\hat T$ denote the linear part of the map realized by a DNO in which every pointwise map is affine; the biases of $P$ and $Q$ contribute a constant field and are not part of $\hat T$.
Part~(ii) is stated for a scalar field, the multi-channel case following blockwise.
\begin{enumerate}
\item[(i)] \textup{(Soundness, periodic axes.)} If all axes are periodic, then every channel-to-channel block of $\hat T$ lies in $\mathcal{T}$, for every choice of parameters.
The reachable class is therefore exactly the translation-structured operators.
\item[(ii)] \textup{(Completeness.)} For every $T\in\mathcal{T}$ with $\sepr(T)=r$, a DNO with $L=d$ layers, $H=r$ heads and $c=dr+2$ channels realizes $T$ exactly, provided the coordinate network can interpolate the required kernel values ($N_\alpha$ on a periodic axis; $2N_\alpha-1$ on a non-periodic one).
The number of heads is $\sepr(T)$ and is independent of the grid resolution; the width sufficient for exact interpolation is not.
In the continuum the same construction attains any prescribed accuracy $\opnorm{T-\hat T}\le\epsilon$ with a fixed kernel generator: the coordinate networks approximate any continuous target kernels in the sup norm, and Lemma~\ref{lem:stability} converts a kernel error $\eta$ into an operator error $C\eta$.
\end{enumerate}
\end{sthm}

\begin{proof}
\textit{(i).}
Each axial stage is $\bigotimes_\beta K_\beta$ with $K_\alpha$ circulant and $K_\beta=I$ otherwise, hence lies in $\mathcal{T}$ with separation rank one.
The maps $P$, $Q$, $W^{(l)}$ and the affine $\Psi^{(l)}$ act pointwise and therefore have spatial factor $\bigotimes_\alpha I\in\mathcal{T}$.
The space $\mathcal{T}$ is a linear subspace, so it is closed under the sums produced by concatenation, residual addition and channel mixing.
It is closed under composition because
\begin{equation}
\Bigl(\bigotimes_\alpha K_\alpha\Bigr)\Bigl(\bigotimes_\alpha K'_\alpha\Bigr)
=\bigotimes_\alpha K_\alpha K'_\alpha
\end{equation}
and circulant matrices form a commutative algebra.
Every operation in~\eqref{eq:dno-layer} therefore keeps the realized operator in $\mathcal{T}$.
Channel mixing multiplies each spatial factor by a scalar, so the argument applies blockwise.

\textit{(ii).}
Write $T=\sum_{j=1}^{r}\bigotimes_\alpha K^{(j)}_\alpha$.
Index the latent channels by $\{0\}\cup\{(l,j):1\le l\le d,\,1\le j\le r\}\cup\{\star\}$, and let $P$ write the input into channel $0$.
At layer $l-1$, for $l=1,\dots,d$, let $W^{(l-1)}$ route channel $(l-1,j)$ into head $j$ (channel $0$ for $l=1$), let head $j$ use along axis $l$ the kernel of $K^{(j)}_l$, and let $\Psi^{(l-1)}$ write the axis-$l$ output of head $j$ into channel $(l,j)$.
Channel $(l,j)$ holds zero before layer $l-1$, so the residual update gives
\begin{equation}
v^{(l)}_{(l,j)}
=K^{(j)}_l\,v^{(l-1)}_{(l-1,j)}
=K^{(j)}_l\cdots K^{(j)}_1 u.
\end{equation}
Operators on distinct axes commute, and no product of two Toeplitz matrices along the same axis is formed, so after $d$ layers
\begin{equation}
v^{(d)}_{(d,j)}
=\Bigl(\bigotimes_\alpha K^{(j)}_\alpha\Bigr)u.
\end{equation}
The map $\Psi^{(d-1)}$ writes $\sum_j(\cdot)$ into channel $\star$; $Q$ reads that channel and yields $Tu$.
Affine maps are represented exactly under~\ref{ass:pointwise}.

Each $K^{(j)}_\alpha$ is determined by its kernel values at the realized displacements: $N_\alpha$ on a periodic axis and $2N_\alpha-1$ on a non-periodic axis.
A coordinate network wide enough to interpolate that many points reproduces them exactly.
The continuum statement follows by approximating the required continuous kernels in the sup norm to accuracy $\eta=\epsilon/C$ (universal approximation on each compact $D_\alpha$, after dividing out the envelope $w_\lambda$, which is bounded away from zero) and applying Lemma~\ref{lem:stability}.
\end{proof}

\begin{scor}[Differential operators have low separation rank]
\label{cor:diffop}
Let $\mathcal{D}=\sum_{|\bm\beta|\le p}c_{\bm\beta}\,\partial^{\bm\beta}$ be a constant-coefficient linear differential operator of order $p$ on $\T^d$, discretized spectrally.
Then
\begin{equation}
\sepr(\mathcal{D})\;\le\;\binom{p+d-1}{d-1},
\end{equation}
so a DNO with $d$ layers and $\binom{p+d-1}{d-1}$ heads realizes $\mathcal{D}$ exactly at any resolution, under the interpolation proviso of Theorem~\ref{thm:axial}(ii).
In particular $\sepr(\partial_\alpha)=\sepr(\partial_\alpha\partial_\beta)=1$, $\sepr(\nabla^2)\le d$ with equality for $d=2$, and $\sepr((\nabla^2)^2)=3$ for $d=2$.
\end{scor}

\begin{proof}
The Fourier symbol is the polynomial $\hat{\mathcal{D}}(\bm\xi)=\sum_{|\bm\beta|\le p}c_{\bm\beta}(i\bm\xi)^{\bm\beta}$ of total degree at most $p$.
Grouping monomials by their exponents in the first $d-1$ variables,
\begin{equation}
\hat{\mathcal{D}}(\bm\xi)
=\sum_{|\bm\gamma|\le p}\Bigl(\prod_{\alpha=1}^{d-1}(i\xi_\alpha)^{\gamma_\alpha}\Bigr)\,
q_{\bm\gamma}(i\xi_d),
\end{equation}
where $\bm\gamma$ ranges over multi-indices in $d-1$ variables of total degree at most $p$ and $q_{\bm\gamma}$ is univariate.
Each summand is a product of univariate functions, hence rank one, and the number of admissible $\bm\gamma$ is $\binom{p+d-1}{d-1}$.
The $d$-dimensional discrete Fourier transform is a tensor product of one-dimensional transforms, so it maps rank-one symbol terms to rank-one stencil terms and the two separation ranks agree.

For instance, $\nabla^2$, the decomposition $\sum_\alpha\xi_\alpha^2$ has $d$ rank-one terms.
For $d=2$, evaluating $\xi_1^2+\xi_2^2$ at $\xi_\alpha\in\{0,1\}$ gives the non-singular matrix $\bigl(\begin{smallmatrix}0&1\\1&2\end{smallmatrix}\bigr)$, so the rank is exactly two.
For $(\nabla^2)^2$ with $d=2$, $\xi_1^4+2\xi_1^2\xi_2^2+\xi_2^4$ groups into three rank-one terms, and evaluation at $\xi_\alpha\in\{0,1,2\}$ gives a non-singular $3\times 3$ matrix.
\end{proof}

\subsection{Universality of the decoupled factorization}
\label{sec:theory-universal}

The Methods postulate that the evolution operator factorizes into a bank of input-independent linear spatial operators followed by a pointwise nonlinear response.
This subsection shows that the postulate costs nothing in approximation power, that DNO realizes the factorization, and that the converse holds.

Throughout, $\Omega=\T^d$ and $\tau_{\bm a}u(\cdot)=u(\cdot-\bm a)$.
An operator $\mathcal{G}$ on a shift-invariant set $K$ is \emph{translation equivariant} if $\mathcal{G}(\tau_{\bm a}u)=\tau_{\bm a}\mathcal{G}(u)$ for all $u\in K$ and $\bm a\in\T^d$.
By Arzel\`a--Ascoli, a subset of $C(\T^d)$ is precompact if and only if it is uniformly bounded and equicontinuous, so any ensemble with a uniform bound on a H\"older or $C^1$ norm has compact closure.
For compact $K_0$, the orbit $K=\bigcup_{\bm a}\tau_{\bm a}K_0$ is compact: with $\omega$ the modulus of continuity of $K_0$,
\begin{equation}
\norm{\tau_{\bm a}u-\tau_{\bm a'}u'}_\infty
\le\norm{u-u'}_\infty+\omega(|\bm a-\bm a'|),
\end{equation}
so $(\bm a,u)\mapsto\tau_{\bm a}u$ is continuous on the compact set $\T^d\times K_0$.

\begin{slem}[Axial realization of a local encoder]
\label{lem:encoder}
Let $\rho^1_\delta$ be continuous, non-negative, supported in $[-\delta,\delta]$ with $\int\rho^1_\delta=1$, and let $\rho_\delta(\bm z)=\prod_\alpha\rho^1_\delta(z_\alpha)$.
Let $\bm y_1,\dots,\bm y_n$ enumerate a uniform grid of mesh $\delta$ on $\T^d$ and define
\begin{equation}
\label{eq:encoder}
E_\delta(u)=\bigl((\rho_\delta*u)(\bm y_1),\dots,(\rho_\delta*u)(\bm y_n)\bigr)\in\R^{n d_u}.
\end{equation}
Then a DNO with $L=d$ layers, $H=n$ heads and $c=dn+2$ channels produces, at every $\bm x$ simultaneously, the concatenated feature vector $E_\delta(\tau_{-\bm x}u)$ as the axis-$d$ sub-block of its final-layer axial output $\bm z^{(d-1)}(\bm x)$.
\end{slem}

\begin{proof}
Put $g_i(\bm z):=\rho_\delta(\bm z+\bm y_i)=\prod_\alpha\rho^1_\delta(z_\alpha+y_{i,\alpha})$, a rank-one separable kernel.
Then
\begin{equation}
(g_i*u)(\bm x)
=(\rho_\delta*u)(\bm x+\bm y_i)
=\bigl(E_\delta(\tau_{-\bm x}u)\bigr)_i.
\end{equation}
Each $g_i$ has separation rank one, so the construction of Theorem~\ref{thm:axial}(ii) with $r=1$ per head and $H=n$ heads assembles all $n$ features in $d$ layers.
\end{proof}

\begin{slem}[Finite-dimensional reduction]
\label{lem:reduction}
Let $K\subset C(\T^d;\R^{d_u})$ be compact and $\mathcal{J}:K\to\R^{d_u}$ continuous.
For every $\epsilon>0$ there exist $\delta>0$, a corresponding $n=n(\delta)$, a compact neighbourhood $\mathcal{S}\supset E_\delta(K)$ in $\R^{nd_u}$ and a continuous map $J:\mathcal{S}\to\R^{d_u}$ such that
\begin{equation}
\sup_{u\in K}\bigl|\mathcal{J}(u)-J\bigl(E_\delta(u)\bigr)\bigr|\;\le\;\epsilon .
\end{equation}
\end{slem}

\begin{proof}
Since $K$ is compact in $C(\T^d;\R^{d_u})$, it is uniformly bounded and
equicontinuous. Hence there exists a common modulus of continuity $\omega$
such that
\[
|u(\bm x)-u(\bm y)|\le \omega(|\bm x-\bm y|)
\qquad
\text{for all }u\in K,\ \bm x,\bm y\in\T^d .
\]

First we show that $E_\delta(u)$ determines a uniformly accurate
reconstruction of $u$ when $\delta$ is small. Since $\rho_\delta$ is supported
in a cube of diameter $\sqrt d\,\delta$ and has unit mass,
\[
\begin{aligned}
|(\rho_\delta*u)(\bm x)-u(\bm x)|
&=
\left|
\int \rho_\delta(\bm z)
\bigl(u(\bm x-\bm z)-u(\bm x)\bigr)\,d\bm z
\right| \\
&\le
\int \rho_\delta(\bm z)\,
\omega(|\bm z|)\,d\bm z
\le
\omega(\sqrt d\,\delta).
\end{aligned}
\]
Thus $\rho_\delta*u$ is uniformly close to $u$ on $K$.

Let $I_\delta E_\delta(u)$ denote the multilinear interpolation from the grid
values contained in $E_\delta(u)$. On each grid cell, multilinear interpolation
is a convex combination of the values at the cell vertices. Since
$\rho_\delta*u$ has the same modulus of continuity $\omega$, the interpolation
error satisfies
\[
\|I_\delta E_\delta(u)-\rho_\delta*u\|_\infty
\le
\omega(\sqrt d\,\delta).
\]
Therefore
\[
\|I_\delta E_\delta(u)-u\|_\infty
\le
\|I_\delta E_\delta(u)-\rho_\delta*u\|_\infty
+
\|\rho_\delta*u-u\|_\infty
\le
2\omega(\sqrt d\,\delta).
\]
This is the reconstruction estimate.

Next use the continuity of $\mathcal J$. Since $\mathcal J$ is continuous on
the compact set $K$, it is uniformly continuous. Hence there exists
$\eta>0$ such that
\[
\|u-v\|_\infty\le \eta
\quad\Longrightarrow\quad
|\mathcal J(u)-\mathcal J(v)|\le \epsilon/2 .
\]
Choose $\delta$ small enough that
\[
2\omega(\sqrt d\,\delta)\le \eta/4.
\]
Then, if
\[
\|E_\delta(u)-E_\delta(v)\|_\infty\le \eta/2,
\]
the contraction property of multilinear interpolation gives
\[
\|I_\delta E_\delta(u)-I_\delta E_\delta(v)\|_\infty
\le
\|E_\delta(u)-E_\delta(v)\|_\infty
\le
\eta/2.
\]
Using the reconstruction estimate for both $u$ and $v$,
\[
\begin{aligned}
\|u-v\|_\infty
&\le
\|u-I_\delta E_\delta(u)\|_\infty
+
\|I_\delta E_\delta(u)-I_\delta E_\delta(v)\|_\infty
+
\|I_\delta E_\delta(v)-v\|_\infty \\
&\le
\eta/4+\eta/2+\eta/4
=
\eta .
\end{aligned}
\]
Consequently,
\[
\|E_\delta(u)-E_\delta(v)\|_\infty\le \eta/2
\quad\Longrightarrow\quad
|\mathcal J(u)-\mathcal J(v)|\le \epsilon/2 .
\]

Now set
\[
S_0:=E_\delta(K)\subset\R^{nd_u}.
\]
This set is compact because $K$ is compact and $E_\delta$ is continuous.
For every $\bm\xi\in S_0$, choose one preimage
$u_{\bm\xi}\in K$ such that
\[
E_\delta(u_{\bm\xi})=\bm\xi.
\]
Define
\[
J_0(\bm\xi):=\mathcal J(u_{\bm\xi}),
\qquad \bm\xi\in S_0.
\]
It is uniformly stable at scale $\eta/2$. 
If $\bm\xi,\bm\xi'\in S_0$ and
$\|\bm\xi-\bm\xi'\|_\infty\le \eta/2$, then
\[
\|E_\delta(u_{\bm\xi})-E_\delta(u_{\bm\xi'})\|_\infty
=
\|\bm\xi-\bm\xi'\|_\infty
\le
\eta/2,
\]
and therefore
\[
|J_0(\bm\xi)-J_0(\bm\xi')|
=
|\mathcal J(u_{\bm\xi})-\mathcal J(u_{\bm\xi'})|
\le
\epsilon/2.
\]
Moreover, for every $u\in K$, since $u_{E_\delta(u)}$ has the same encoder
value as $u$,
\[
|J_0(E_\delta(u))-\mathcal J(u)|
=
|\mathcal J(u_{E_\delta(u)})-\mathcal J(u)|
\le
\epsilon/2.
\]

It remains to replace $J_0$ by a continuous map. Let
$\{\bm\xi_i\}_{i=1}^M$ be a finite $\eta/16$-net of $S_0$, and define
\[
\chi_i(\bm\xi)
=
\max\left\{0,1-\frac{4\|\bm\xi-\bm\xi_i\|_\infty}{\eta}\right\}.
\]
Each $\chi_i$ is continuous and is supported in the ball
$\|\bm\xi-\bm\xi_i\|_\infty<\eta/4$.
Define the compact neighbourhood
\[
\mathcal S
:=
\{\bm\xi\in\R^{nd_u}:\operatorname{dist}(\bm\xi,S_0)\le \eta/8\}.
\]
For every $\bm\xi\in\mathcal S$, there exists $\bm\xi'\in S_0$ with
$\|\bm\xi-\bm\xi'\|_\infty\le \eta/8$, and then a net point $\bm\xi_i$ with
$\|\bm\xi'-\bm\xi_i\|_\infty\le \eta/16$. Hence
\[
\|\bm\xi-\bm\xi_i\|_\infty
\le
3\eta/16
<
\eta/4,
\]
so at least one $\chi_i(\bm\xi)$ is positive. Therefore the following map is
well-defined and continuous on $\mathcal S$:
\[
J(\bm\xi)
=
\frac{\sum_{i=1}^M \chi_i(\bm\xi)J_0(\bm\xi_i)}
{\sum_{i=1}^M \chi_i(\bm\xi)}.
\]

Finally, take $\bm\xi\in S_0$. If $\chi_i(\bm\xi)>0$, then
$\|\bm\xi-\bm\xi_i\|_\infty<\eta/4<\eta/2$, so
\[
|J_0(\bm\xi_i)-J_0(\bm\xi)|\le \epsilon/2.
\]
Since $J(\bm\xi)$ is a convex combination of such values $J_0(\bm\xi_i)$,
\[
|J(\bm\xi)-J_0(\bm\xi)|\le \epsilon/2
\qquad
\text{for all }\bm\xi\in S_0.
\]
Thus, for every $u\in K$,
\[
\begin{aligned}
|J(E_\delta(u))-\mathcal J(u)|
&\le
|J(E_\delta(u))-J_0(E_\delta(u))|
+
|J_0(E_\delta(u))-\mathcal J(u)| \\
&\le
\epsilon/2+\epsilon/2
=
\epsilon .
\end{aligned}
\]
This proves the claim.
\end{proof}

\begin{sthm}[Universality of DNO for translation-equivariant operators]
\label{thm:universal}
Let $K\subset C(\T^d;\R^{d_u})$ be compact and shift-invariant, and let $\mathcal{G}:K\to C(\T^d;\R^{d_u})$ be continuous and translation equivariant.
Then for every $\epsilon>0$ there exists a DNO $\hat{\mathcal{G}}$ with $L=d$ layers, finitely many heads and channels, and kernels of the form~\eqref{eq:kernel-param}, such that
\begin{equation}
\sup_{u\in K}\;\norm{\mathcal{G}(u)-\hat{\mathcal{G}}(u)}_{\infty}\;\le\;\epsilon .
\end{equation}
\end{sthm}

\begin{proof}
\textit{Step 1.}
Define $\mathcal{J}:K\to\R^{d_u}$ by $\mathcal{J}(v)=\mathcal{G}(v)(\bm 0)$.
This is continuous because $\mathcal{G}$ is continuous into $C(\T^d)$ and evaluation at a point is continuous in the sup norm.
Equivariance applied with $v=\tau_{-\bm x}u$ gives $\mathcal{G}(u)=\tau_{\bm x}\mathcal{G}(\tau_{-\bm x}u)$, and hence
\begin{equation}
\label{eq:equiv-reduction}
\mathcal{G}(u)(\bm x)=\mathcal{J}(\tau_{-\bm x}u),\qquad \bm x\in\T^d,\ u\in K .
\end{equation}
Shift-invariance of $K$ guarantees $\tau_{-\bm x}u\in K$.

\textit{Step 2.}
Apply Lemma~\ref{lem:reduction} with tolerance $\epsilon/3$ to obtain $\delta$, $n$, the compact neighbourhood $\mathcal{S}\supset E_\delta(K)$ and a continuous $J$ on $\mathcal{S}$.
By the universal approximation theorem\cite{hornik1991approximation} there is a pointwise network $\Psi$ with
\begin{equation}
\sup_{\bm\xi\in\mathcal{S}}\bigl|J(\bm\xi)-\Psi(\bm\xi)\bigr|\le\epsilon/3.
\end{equation}

\textit{Step 3.}
By Lemma~\ref{lem:encoder}, the network $\tilde{\mathcal{G}}$ with $d$ layers and $n$ heads that uses the exact kernels $g_i$ in place of~\eqref{eq:kernel-param} produces $E_\delta(\tau_{-\bm x}u)$ at every $\bm x$.
Choose its final-layer pointwise map $\Psi^{(d-1)}$ to be $\Psi$ acting on that sub-block.
Since $E_\delta(\tau_{-\bm x}u)\in E_\delta(K)\subset\mathcal{S}$ by shift-invariance of $K$,
\begin{equation}
\bigl|\mathcal{G}(u)(\bm x)-\tilde{\mathcal{G}}(u)(\bm x)\bigr|
=\bigl|\mathcal{J}(\tau_{-\bm x}u)-\Psi\bigl(E_\delta(\tau_{-\bm x}u)\bigr)\bigr|
\le\frac{\epsilon}{3}+\frac{\epsilon}{3},
\end{equation}
uniformly in $\bm x$ and $u\in K$.

\textit{Step 4.}
The kernels $g_i$ are continuous on the compact displacement set. Dividing out the envelope $w_\lambda$, which is bounded away from zero, yields a continuous target for each coordinate network, so the universal approximation theorem supplies parameters reproducing the $g_i$ within any $\eta_0>0$.
Let $\hat{\mathcal{G}}$ be the resulting DNO, with kernels of the form~\eqref{eq:kernel-param}.
Lemma~\ref{lem:stability} bounds $\sup_{u\in K}\norm{\tilde{\mathcal{G}}(u)-\hat{\mathcal{G}}(u)}_\infty$ by $C\eta_0$.
Choosing $\eta_0=\epsilon/(3C)$ makes this at most $\epsilon/3$.
Summing the three contributions gives the bound.
\end{proof}

\begin{sprop}[Equivariance is necessary: the hypothesis class is characterized exactly]
\label{prop:sharp}
On $\T^d$ every DNO is exactly translation equivariant.
Consequently, if $\sup_{u\in K}\norm{\mathcal{G}(u)-\hat{\mathcal{G}}(u)}_\infty\le\epsilon$ for a shift-invariant $K$, then
\begin{equation}
\sup_{u\in K,\,\bm a\in\T^d}\norm{\mathcal{G}(\tau_{\bm a}u)-\tau_{\bm a}\mathcal{G}(u)}_\infty\le 2\epsilon.
\end{equation}
Together with Theorem~\ref{thm:universal}, the closure of the DNO hypothesis class on a shift-invariant compact set is exactly the set of continuous translation-equivariant operators.
\end{sprop}

\begin{proof}
Axial integral operators on the torus are convolutions and therefore commute with $\tau_{\bm a}$.
Pointwise maps, channel mixing and residual addition commute with $\tau_{\bm a}$ trivially.
Equivariance is preserved by composition, so $\hat{\mathcal{G}}\tau_{\bm a}=\tau_{\bm a}\hat{\mathcal{G}}$.
Then
\begin{equation}
\norm{\mathcal{G}(\tau_{\bm a}u)-\tau_{\bm a}\mathcal{G}(u)}_\infty
\le\norm{\mathcal{G}(\tau_{\bm a}u)-\hat{\mathcal{G}}(\tau_{\bm a}u)}_\infty
+\norm{\tau_{\bm a}\bigl(\hat{\mathcal{G}}(u)-\mathcal{G}(u)\bigr)}_\infty\le 2\epsilon,
\end{equation}
since $\tau_{\bm a}$ is a sup-norm isometry.
\end{proof}

\section{Network architecture details}
\label{sec:network}

\subsection{Common input--output formulation}

All models solve the same single-step prediction problem. Given one normalized state snapshot, the model predicts the state at the next sampled time, and the prediction is fed back as the input for an autoregressive rollout. The input consists of a single time frame for all three systems. The Kolmogorov-flow state contains one channel, the vorticity $\omega$. The Rayleigh–Bénard state contains buoyancy, pressure and two velocity components, whereas the Rayleigh–Taylor state contains density and three velocity components. The network output has the same number of channels as the input.

The implementation stores a two-dimensional field as
$\mathbb{R}^{B\times T\times N_x\times N_y\times d_u}$ and a three-dimensional field as
$\mathbb{R}^{B\times T\times N_x\times N_y\times N_z\times d_u}$, where $B$ is the batch size, $T=1$ is the input time window and $d_u$ is the number of physical channels. The input lifting is pointwise in space and consists of a $1\times1$ channel projection, a GELU activation and a second projection. Let $c$ denote the latent width.  The output projection is also pointwise in space and has the form
\begin{equation}
\underbrace{\operatorname{Conv1d}(c,c/2,1)}_{c\,\to\,c/2}
\;\longrightarrow\;\operatorname{GELU}\;\longrightarrow\;
\underbrace{\operatorname{Conv1d}(c/2,d_u,1)}_{c/2\,\to\,d_u}.
\label{eq:supp-output-head}
\end{equation}
Thus, at each spatial location, the channel dimension changes from $c$ to $c/2$ and then to $d_u$.

\subsection{Implemented DNO block}
\label{sec:dno-implemented}

A DNO consists of $L$ residual blocks indexed by $l=0,\dots,L-1$.  In a two-dimensional block, the latent field $\bm v^{(l)}$ is projected into $H$ heads, each with $d_h$ channels per head,
\begin{equation}
[\bm v_1^{(l)},\dots,\bm v_H^{(l)}]=\operatorname{reshape}\!\left(W_v^{(l)}\bm v^{(l)}\right),
\qquad
W_v^{(l)}:\mathbb{R}^{c}\to\mathbb{R}^{Hd_h},
\label{eq:supp-value-projection-2d}
\end{equation}
where $W_v^{(l)}$ is bias-free.  For head $h$, the two axial responses on a discrete grid are
\begin{align}
\bm z_x^{(l,h)}(i,j)
  &=\sum_{m=1}^{N_x}K_{x,h}^{(l)}(i,m)\,\bm v_h^{(l)}(m,j),\\
\bm z_y^{(l,h)}(i,j)
  &=\sum_{m=1}^{N_y}K_{y,h}^{(l)}(j,m)\,\bm v_h^{(l)}(i,m).
\label{eq:supp-axial-2d}
\end{align}
The $2H$ axial responses are concatenated in the channel dimension and processed at every spatial location by
\begin{equation}
\Psi^{(l)}:\mathbb{R}^{2Hd_h}\to\mathbb{R}^{c},
\qquad
\bm v^{(l+1)}=\bm v^{(l)}+\Psi^{(l)}\!\left(\operatorname{Concat}_{h}\left[\bm z_x^{(l,h)},\bm z_y^{(l,h)}\right]\right).
\label{eq:supp-dno-layer-2d}
\end{equation}
Each $\Psi^{(l)}$ is an MLP with two linear layers and widths $[2Hd_h,c,c]$, with GELU between the linear layers.

\subsection{Relative-position-conditioned axial kernels}
\label{sec:dno-kernels}

The axial matrices are not stored as free parameters at every grid displacement.  Instead, for each spatial axis $\alpha$, a coordinate MLP maps a scalar relative displacement to all head--layer kernel coefficients,
\begin{equation}
 g_\alpha:\mathbb{R}\to\mathbb{R}^{HL},
 \qquad
 g_\alpha(\xi)=\operatorname{MLP}_\alpha(\xi).
\label{eq:supp-kernel-generator}
\end{equation}
The kernel coefficient used by layer $l$ and head $h$ is
\begin{equation}
 K_{\alpha,h}^{(l)}(i,j)
  =
  \frac{[g_\alpha(\xi_{\alpha,ij})]_{(h,l)}}
  {\lambda^{\,|\xi_{\alpha,ij}|}},
  \qquad
  \lambda>1,
\label{eq:supp-kernel}
\end{equation}
where $\xi_{\alpha,ij}=x_{\alpha,i}-x_{\alpha,j}$ is the relative coordinate displacement between grid points $i$ and $j$ along axis $\alpha$. The learnable scalar $\lambda$ is initialized to $100$ and shared across axes, heads and layers.  The coordinate MLPs use GELU and three hidden layers.  They depend only on the relative coordinate, not on the input state, so the axial kernels are fixed for all snapshots evaluated by a trained model.

The boundary conventions are system dependent.  Both axes are periodic for Kolmogorov flow.  The horizontal $x$ axis is periodic and the wall-normal $y$ axis is non-periodic for Rayleigh--B\'enard convection.  The horizontal $x$ and $y$ axes are periodic and the wall-normal $z$ axis is non-periodic for Rayleigh--Taylor turbulence.  No additional convolutional padding is used by the DNO block. Each spatial axis has an independent coordinate MLP.

\subsection{Model configurations and hyperparameters}
\label{sec:model-configurations}

The hyperparameters used for the reported comparisons are summarized in
Tables~\ref{tab:dno-architecture} and~\ref{tab:baseline-architecture}.  For
the DNO configurations, $c$ is the latent width, $L$ is the number of
residual DNO blocks, $H$ is the number of heads and $d_h$ is the head width.

The baseline models use the following architectures. FNO~\cite{li2021fourier} uses a pointwise lifting followed by spectral convolutions and channel-wise $1\times1$ convolutions, GELU between spectral layers, and a two-layer pointwise output head. FFNO~\cite{tran2023factorized} uses factorized one-dimensional Fourier mixing along each axis, followed by factorized feed-forward blocks and residual updates. FactFormer~\cite{li2023factformer} uses factorized attention with rotary positional encoding. U-Net~\cite{ronneberger2015unet} uses the standard multiscale encoder--decoder construction. Its two-dimensional implementation concatenates the coordinate grid to the field and uses padded $3\times3$ convolutions, batch normalization and ReLU; its three-dimensional implementation uses padded $3\times3\times3$ convolutions, group normalization, ReLU, max pooling and nearest-neighbour interpolation in the decoder.

The exact baseline hyperparameters are listed in Table~\ref{tab:baseline-architecture}. Here, $L$ denotes the number of network layers, $c$ denotes the channel or feature width, and ``modes'' specifies the number of retained Fourier modes along each spatial axis for FNO and FFNO. For FactFormer, $H$ is the number of attention heads and $d_h$ is the feature dimension of each head. For U-Net, $c_{\mathrm{base}}$ denotes the initial channel width of the encoder--decoder.

\begin{table}[htbp]
\centering
\caption{\textbf{DNO architecture settings used for the reported results.}}
\label{tab:dno-architecture}
\small
\begin{tabularx}{\textwidth}{@{}lXXX@{}}
\toprule
Quantity & Kolmogorov flow & Rayleigh--B\'enard convection & Rayleigh--Taylor turbulence \\
\midrule
Physical input/output channels & $1/1$ & $4/4$ & $4/4$ \\
Input time window & $1$ & $1$ & $1$ \\
Latent width $c$ & $128$ & $128$ & $72$ \\
DNO blocks $L$ & $10$ & $10$ & $5$ \\
Heads $H$ & $10$ & $10$ & $10$ \\
Head width $d_h$ & $32$ & $32$ & $8$ \\
Kernel-MLP hidden widths & $(128,128,128)$ & $(128,128,128)$ & $(256,256,256)$ \\
\bottomrule
\end{tabularx}
\end{table}

\begin{table}[htbp]
\centering
\caption{\textbf{Baseline architecture settings used for the reported results.}}
\label{tab:baseline-architecture}
\scriptsize
\begin{tabularx}{\textwidth}{@{}lXXX@{}}
\toprule
Model & Kolmogorov flow & Rayleigh--B\'enard convection & Rayleigh--Taylor turbulence \\
\midrule
FNO & $L=5$, $c=40$, modes $(45,45)$ & $L=5$, $c=90$, modes $(80,20)$ & $L=5$, $c=45$, modes $(24,24,24)$ \\
FFNO & $L=5$, $c=196$, modes $(64,64)$ & $L=12$, $c=128$, modes $(240,60)$ & $L=5$, $c=60$, modes $(60,60,60)$ \\
FactFormer & $L=5$, $c=256$, $H=10$, $d_h=32$ & $L=10$, $c=128$, $H=10$, $d_h=32$ & $L=5$, $c=48$, $H=5$, $d_h=8$ \\
U-Net & $L=4$, $c_{\mathrm{base}}=104$ & $L=4$, $c_{\mathrm{base}}=256$ & $L=4$, $c_{\mathrm{base}}=64$ \\
\bottomrule
\end{tabularx}
\end{table}

\subsection{Training and optimization settings}
\label{sec:optimization-settings}

All models use Adam and the one-step relative $L^2$ loss described in the Methods.  The learning rate is $10^{-3}$ for every Kolmogorov-flow and Rayleigh--B\'enard model.  In the Rayleigh--Taylor experiments, DNO, FNO and U-Net use $10^{-3}$, whereas FFNO and FactFormer use $5\times10^{-4}$.  The scheduler multiplies the learning rate by $0.7$ every $20{,}000$ optimizer steps for the Kolmogorov-flow DNO, FNO, FFNO and U-Net runs, and every $2{,}000$ steps for Kolmogorov-flow FactFormer.  The corresponding interval is $5{,}000$ steps for all Rayleigh--B\'enard and Rayleigh--Taylor models.  All models use a batch size of $2$ and a $5$-h training budget for Kolmogorov flow, a batch size of $2$ and a $10$-h training budget for Rayleigh--B\'enard convection, and a batch size of $1$ and a $10$-h training budget for Rayleigh--Taylor turbulence.

\section{Additional Results}
\label{sec:additional-results}

This section provides additional visualizations for the Rayleigh--B\'enard and Rayleigh--Taylor experiments of the main text. Section~\ref{sec:rb-evolution} follows the temporal evolution of the Rayleigh--B\'enard buoyancy field predicted by DNO and FFNO for all five initial buoyancy amplitudes. For Rayleigh--Taylor turbulence, Section~\ref{sec:rt-qcrit} compares the three-dimensional vortical structures predicted by DNO and FFNO with those of the reference simulation.

\subsection{Temporal evolution of Rayleigh--B\'enard convection}
\label{sec:rb-evolution}

\begin{figure}[!ht]
\centering
\includegraphics[width=\textwidth]{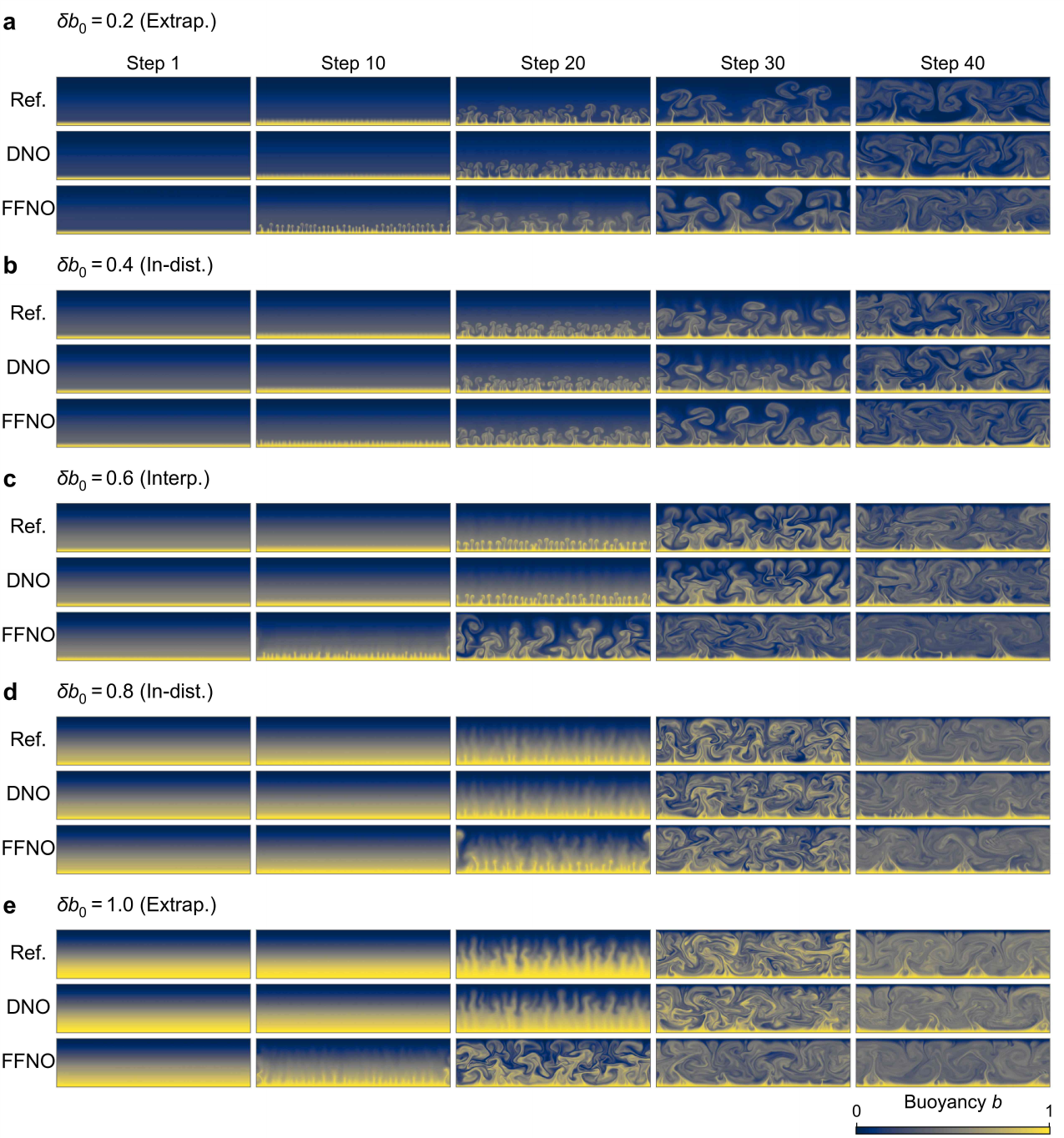}
\caption{\textbf{Temporal evolution of the buoyancy field in Rayleigh--B\'enard convection.}
Reference and predicted buoyancy fields $b$ at rollout steps 1, 10, 20, 30 and 40 for \textbf{a}, $\delta b_0=0.2$ (extrapolation), \textbf{b}, $\delta b_0=0.4$ (in-distribution), \textbf{c}, $\delta b_0=0.6$ (interpolation), \textbf{d}, $\delta b_0=0.8$ (in-distribution) and \textbf{e}, $\delta b_0=1.0$ (extrapolation). Both models are trained on the trajectories at $\delta b_0=0.4$ and $0.8$.}
\label{fig:rb-evolution}
\end{figure}

Fig.~\ref{fig:rb-evolution} follows the evolution of the buoyancy field $b$ over rollout steps 1--40 for all five evaluation amplitudes, comparing DNO with FFNO, the baseline with the lowest one-step error at both training amplitudes (Fig.~3a of the main text). Both models are trained on the two trajectories at $\delta b_0=0.4$ and $0.8$.

In the reference simulations, the field remains nearly horizontally uniform up to step 10. Between steps 10 and 20, the thermal boundary layer at the bottom wall becomes unstable and releases plumes, which then grow into convective structures that span the cell. The form of the plumes depends on $\delta b_0$: small mushroom-shaped plumes appear for $\delta b_0\le 0.6$, and broad, diffuse fingers for $\delta b_0\ge 0.8$.

DNO reproduces this evolution at all five amplitudes. It keeps the field quiescent through step 10, releases plumes at the same stage as the reference, and reproduces their number, size and form at step 20. At later steps, the positions of individual plumes differ from the reference, as expected for chaotic convection after a long autoregressive rollout, but the size of the convective structures and the degree of mixing remain consistent.

By contrast, FFNO triggers the instability too early at every amplitude except $\delta b_0=0.8$. Already at step 10, it releases plumes along the bottom wall, including mushroom-shaped plumes at the training amplitude $\delta b_0=0.4$. The premature onset becomes more severe away from the training amplitudes: at $\delta b_0=0.6$ and $1.0$, FFNO predicts at step 20 large, well-developed structures that the reference reaches only around step 30, and the predicted flow remains ahead of the reference for the rest of the rollout.

\subsection{Three-dimensional vortical structures in Rayleigh--Taylor turbulence}
\label{sec:rt-qcrit}

We consider the three representative test trajectories of the main text, Traj.~1, 2 and 3, which have high, intermediate and low $k_{\mathrm{mean}}$, respectively (Fig.~4 of the main text). To visualize the three-dimensional structure of the mixing layer, we identify vortical regions with the $Q$-criterion~\cite{hunt1988eddies},
\begin{equation}
Q=\tfrac{1}{2}\left(\norm{\bm{\Omega}}_F^2-\norm{\bm{S}}_F^2\right),
\qquad
\bm{S}=\tfrac{1}{2}\left(\nabla\bm{u}+(\nabla\bm{u})^{\mathsf T}\right),
\qquad
\bm{\Omega}=\tfrac{1}{2}\left(\nabla\bm{u}-(\nabla\bm{u})^{\mathsf T}\right),
\label{eq:supp-qcrit}
\end{equation}
where $\bm{S}$ and $\bm{\Omega}$ are the strain-rate and rotation-rate tensors and $\norm{\cdot}_F$ is the Frobenius norm; isosurfaces of positive $Q$ outline vortex cores. $Q$ is computed from the denormalized velocity fields on the $128^3$ grid with second-order finite differences. For each trajectory, all models use the same isosurface level, the standard deviation of the reference $Q$ field, so that differences between the isosurfaces reflect the predicted velocity fields rather than the threshold.

\begin{figure}[!ht]
\centering
\includegraphics[width=0.85\textwidth]{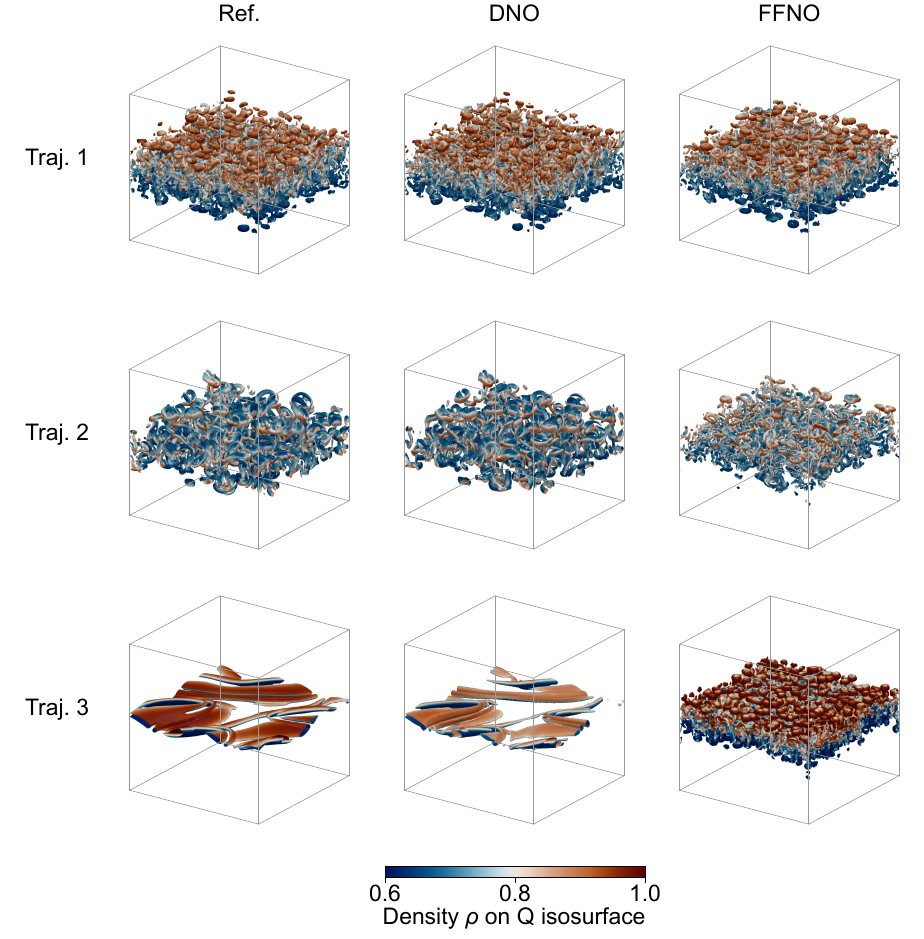}
\caption{\textbf{Three-dimensional vortical structures of Rayleigh--Taylor turbulence at rollout step 45.}
Isosurfaces of the $Q$-criterion (Eq.~\eqref{eq:supp-qcrit}) for Traj.~1--3 (rows), from the reference simulation, DNO and FFNO (columns); both models are trained on a single trajectory. Within each row, the isosurface level is $Q=\operatorname{std}(Q_{\mathrm{ref}})$, the standard deviation of the reference $Q$ field of that trajectory at step 45. Colour shows the density $\rho$ on the isosurface, from light fluid ($\rho=0.6$, blue) to heavy fluid ($\rho=1.0$, red). The vertical axis of each panel is the direction of gravity.}
\label{fig:rt-qcrit}
\end{figure}

Fig.~\ref{fig:rt-qcrit} compares these isosurfaces at rollout step 45. FFNO is shown as the baseline because it is the only baseline whose predicted density field remains physically consistent, at least for Traj.~1.

For Traj.~1, the test case closest to the training condition, both models reproduce the dense population of small vortical structures in the reference. The two models separate as the dominant length scale of the initial interface grows. The reference vortices become larger, forming ring- and tube-like structures for Traj.~2 and a few nearly horizontal sheets for Traj.~3, and DNO follows this change in size and shape, although its sheets for Traj.~3 are less extensive than in the reference. FFNO instead predicts densely packed small structures for all three trajectories, nearly the same morphology as for Traj.~1.

DNO therefore adapts the predicted vortical structures to the initial interface, whereas FFNO remains close to the morphology of the training spectrum regardless of the initial condition.

\section{Ablation study}
\label{sec:ablation-study}

This section provides the full mathematical definitions, matched training budgets, multi-step rollout comparisons and extended kernel diagnostics supporting Fig.~6 of the main text. Whereas Fig.~6 focuses on the two scalar Toeplitz kernel ablations, DNO-conv and DNO (w/o decay), this section also includes two more expressive spatial-operator replacements, DNO-Fourier and DNO-attn, on three-dimensional Rayleigh--Taylor turbulence. Section~\ref{sec:ablation-variants} specifies what each variant changes, Section~\ref{sec:ablation-budget} reports the matched training budgets and one-step test errors, Section~\ref{sec:ablation-results} reports the full 90-step rollout comparison and Section~\ref{sec:ablation-kernels} presents the extended kernel visualization including DNO-attn.

\subsection{Ablation variants of the spatial operator}
\label{sec:ablation-variants}

All five models share the input lifting, the output head of Eq.~\eqref{eq:supp-output-head}, the axis-wise value projections (Eq.~\eqref{eq:supp-value-projection-2d}), the concatenation of the axial responses, the pointwise map $\Psi^{(l)}$ (Eq.~\eqref{eq:supp-dno-layer-2d}) and the residual update. They also share the data and optimization settings of Section~\ref{sec:optimization-settings}. The variants differ only in how the axial kernel $K_{\alpha,h}^{(l)}$ of Eq.~\eqref{eq:supp-axial-2d} is constructed; because the axial response is entirely determined by this kernel, the observed differences are attributable to that choice alone. Let $\xi_{\alpha,rs}=x_{\alpha,r}-x_{\alpha,s}$ denote the relative displacement between two grid points on axis $\alpha$, reduced modulo the period on a periodic axis.

\paragraph{DNO.}
The reference model of Section~\ref{sec:dno-kernels}. Each $K_{\alpha,h}^{(l)}$ is generated by an axis-specific coordinate MLP and modulated by the shared learnable decay envelope (Eq.~\eqref{eq:supp-kernel}). The kernel depends on the relative displacement $\xi_{\alpha,rs}$ alone, so the axial matrix is Toeplitz (circulant on a periodic axis); it does not depend on the input state; and its parameter count is independent of the grid resolution.

\paragraph{DNO (w/o decay).}
The same coordinate-MLP kernel generator as DNO, with the decay envelope $w_\lambda(\xi)=\lambda^{-|\xi|}$ removed so that $K_{\alpha,h}^{(l)}(r,s)=[g_\alpha(\xi_{\alpha,rs})]_{(h,l)}$. The axial matrix remains input-independent, Toeplitz and grid-free, without an explicit locality bias.

\paragraph{DNO-conv.}
The coordinate network and the decay envelope are removed. Each axial kernel is stored as a vector of free parameters---one tap per admissible displacement, independently for every axis, head and layer:
\begin{equation}
K_{\alpha,h}^{(l)}(r,s)=\theta_{\alpha,h}^{(l)}\bigl[\delta_{\alpha,rs}\bigr],
\qquad
\delta_{\alpha,rs}=
\begin{cases}
(r-s)\bmod N_\alpha, & \alpha \text{ periodic},\\[2pt]
r-s, & \alpha \text{ non-periodic}.
\end{cases}
\label{eq:supp-abl-conv}
\end{equation}
On a periodic axis $\theta_{\alpha,h}^{(l)}\in\mathbb{R}^{N_\alpha}$; on the non-periodic axis $\theta_{\alpha,h}^{(l)}\in\mathbb{R}^{2N_\alpha-1}$. The axial matrix remains Toeplitz and input-independent, with the same global receptive field as DNO. Because consecutive taps are unrelated, the filter need not vary smoothly with the displacement, and a trained model cannot be evaluated at a resolution different from the training grid.

\paragraph{DNO-Fourier.}
Each axial integral is evaluated in the spectral domain in the manner of FFNO~\cite{tran2023factorized}. Writing $F_\alpha$ for the DFT matrix along axis $\alpha$ and $m$ for the mode index, the axial kernel takes the form
\begin{equation}
K_{\alpha,h}^{(l)}
= F_\alpha^{-1}\,\operatorname{diag}\!\bigl(R_{\alpha,h}^{(l)}(m)\cdot\mathbf{1}_{m<m_\alpha}\bigr)\,F_\alpha,
\qquad
R_{\alpha,h}^{(l)}(m)\in\mathbb{C}^{d_h\times d_h},
\label{eq:supp-abl-fourier}
\end{equation}
where $R_{\alpha,h}^{(l)}(m)$ is a learnable complex matrix for each retained mode and higher modes are zeroed. Unlike the scalar kernel of DNO, this operator mixes the $d_h$ channels within each head.

\paragraph{DNO-attn.}
Following FactFormer~\cite{li2023factformer}, the axial kernel is generated from the input state rather than from coordinates. At each block, the latent field is projected to $d_p$ channels and averaged over all axes except $\alpha$, then passed through a two-layer MLP to produce a per-point token $\bm p_\alpha^{(l)}(r)\in\mathbb{R}^{d_p}$. Queries and keys are obtained by linear maps on this token and augmented with rotary positional encoding $\mathcal{R}$ at the absolute coordinate. The kernel entry is their inner product, without softmax normalization:
\begin{equation}
K_{\alpha,h}^{(l)}(r,s)
=\frac{1}{\sqrt{3d_h}}\,
\bigl\langle
\mathcal{R}_{x_{\alpha,r}}W_{q,h}^{(l)}\bm p_\alpha^{(l)}(r),\;
\mathcal{R}_{x_{\alpha,s}}W_{k,h}^{(l)}\bm p_\alpha^{(l)}(s)
\bigr\rangle,
\qquad
W_{q,h}^{(l)},W_{k,h}^{(l)}:\mathbb{R}^{d_p}\to\mathbb{R}^{3d_h}.
\label{eq:supp-abl-attn}
\end{equation}
Because $K_{\alpha,h}^{(l)}$ is built from $\bm p_\alpha^{(l)}$, it changes from snapshot to snapshot and depends on both source and target positions rather than on the displacement $\xi_{\alpha,rs}$ alone. This is the only variant with an input-dependent kernel; consequently the axial matrix is neither Toeplitz nor translation-equivariant.

Table~\ref{tab:ablation-variants} summarizes these differences.

\begin{table}[htbp]
\centering
\caption{\textbf{Structural properties of the ablated spatial operators.} ``Input-independent'' indicates that the axial matrices are the same for every input snapshot; ``Toeplitz'' indicates that they depend only on the relative displacement; ``locality bias'' indicates an explicit preference for nearby points; ``grid-free'' indicates that the parameter count does not depend on the grid.}
\label{tab:ablation-variants}
\small
\begin{tabularx}{\textwidth}{@{}lXcccc@{}}
\toprule
Model & Kernel generation & Input-indep. & Toeplitz & Locality & Grid-free \\
\midrule
DNO & coordinate MLP + decay & \cmark & \cmark & \cmark & \cmark \\
DNO-conv & free axial filter & \cmark & \cmark & \xmark & \xmark \\
DNO-Fourier & truncated Fourier & \cmark & \cmark & \xmark & \cmark \\
DNO-attn & axial attention & \xmark & \xmark & \xmark & \cmark \\
DNO (w/o decay) & coordinate MLP & \cmark & \cmark & \xmark & \cmark \\
\bottomrule
\end{tabularx}
\end{table}

\subsection{Matched budgets for the ablation}
\label{sec:ablation-budget}

DNO, DNO-conv and DNO (w/o decay) differ only in how the axial kernel is parameterized, which leaves the cost of a DNO block essentially unchanged; all three therefore use the Rayleigh--Taylor configuration of Table~\ref{tab:dno-architecture} and reach the same peak memory. DNO-Fourier and DNO-attn need substantially more activation memory in their spatial stages and do not fit on a single 40\,GB A100 at that configuration, so their width and depth are reduced until peak memory falls back into the same range as the other three. Table~\ref{tab:ablation-budget} summarizes the resulting configurations, peak memory and mean one-step relative $L^2$ error on held-out snapshots.

\begin{table}[htbp]
\centering
\caption{\textbf{Configurations and training budgets of the ablated models for Rayleigh--Taylor turbulence.} All runs use one training trajectory and a $10$-h budget on a single NVIDIA A100 (40\,GB) GPU. Errors are mean one-step relative $L^2$ errors on held-out snapshots.}
\label{tab:ablation-budget}
\small
\begin{tabular}{@{}llcc@{}}
\toprule
Model & Configuration & Peak memory (GB) & One-step rel. $L^2$ error \\
\midrule
DNO            & $c=72$, $L=5$, $H=10$, $d_h=8$                        & 32.4 & $0.029$ \\
DNO-conv       & $c=72$, $L=5$, $H=10$, $d_h=8$                        & 32.4 & $0.027$ \\
DNO-Fourier    & \begin{tabular}[t]{@{}l@{}}
                    $c=64$, $L=4$, $H=10$, $d_h=8$\\
                    modes $(16,16,16)$
                    \end{tabular}                       & 34.6 & $0.105$ \\
DNO-attn       & $c=64$, $L=4$, $H=10$, $d_h=8$                        & 35.9 & $0.176$ \\
DNO (w/o decay) & $c=72$, $L=5$, $H=10$, $d_h=8$                       & 32.4 & $0.034$ \\
\bottomrule
\end{tabular}
\end{table}

\subsection{Full multi-step rollout comparison}
\label{sec:ablation-results}

\begin{figure}[!ht]
\centering
\includegraphics[width=\textwidth]{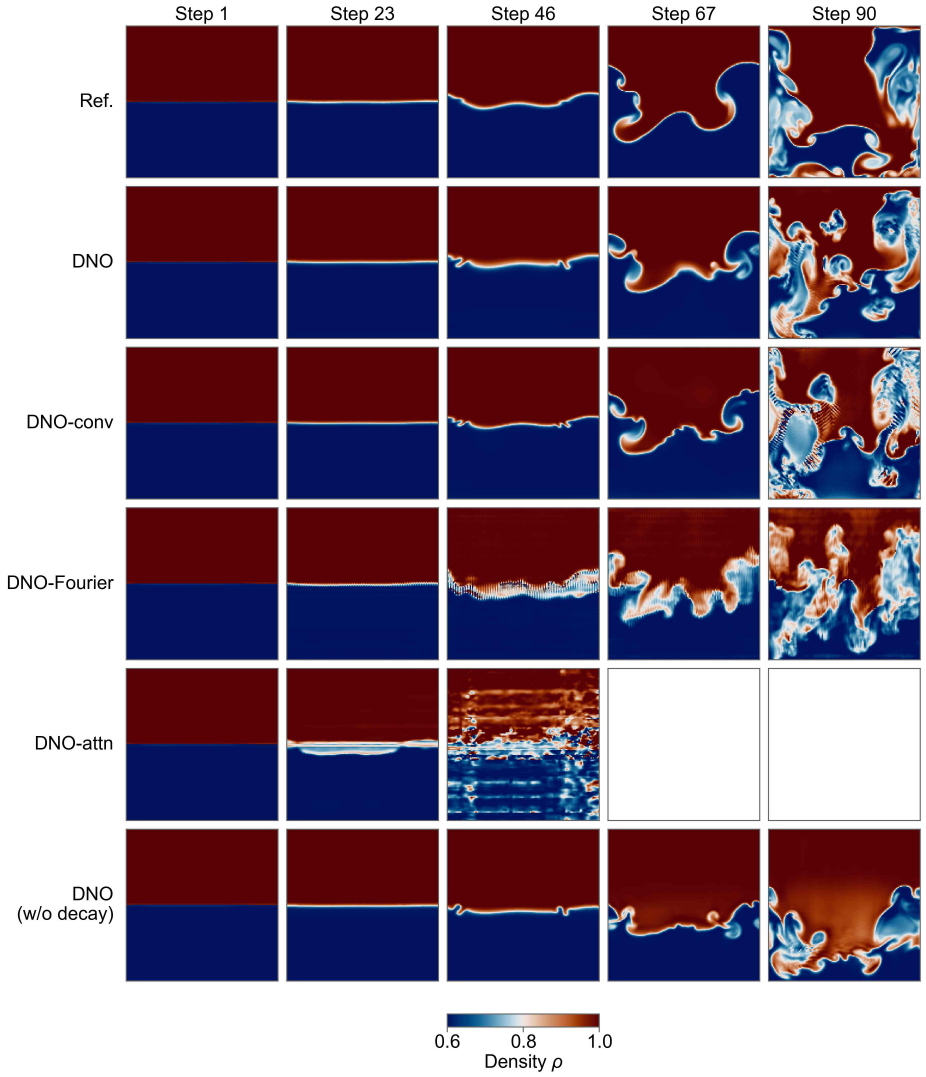}
\caption{\textbf{Ablation of the DNO spatial operator over a 90-step rollout in three-dimensional Rayleigh--Taylor turbulence.}
Vertical cross-sections of density $\rho$ at rollout steps 1, 23, 46, 67 and 90 for the held-out trajectory labelled Traj.~3 in the main text, the low-$k_{\mathrm{mean}}$ case whose initial mean wavenumber lies farthest from that of the training trajectory. Rows compare the reference simulation with DNO, DNO-conv, DNO-Fourier, DNO-attn and DNO (w/o decay). The step-90 snapshots for Ref., DNO, DNO-conv and DNO (w/o decay) are also shown in Fig.~6a of the main text.}
\label{fig:s1}
\end{figure}

Fig.~\ref{fig:s1} shows the full temporal progression of vertical density cross-sections over 90 rollout steps on Traj.~3, complementing the step-90 comparison in Fig.~6a of the main text and extending it to DNO-Fourier and DNO-attn.

Across the rollout, DNO stays closest to the reference, capturing the roll-up of the interface at steps 46 and 67 as well as the large-scale plume arrangement at step 90. Consistent with its slightly lower one-step error ($0.027$ versus $0.029$; Table~\ref{tab:ablation-budget}), DNO-conv is nearly indistinguishable from DNO over steps 1--46. Beyond about step 67, however, grid-scale dispersive oscillations emerge along the interface and fill much of the mixing interior by step 90, reflecting the unconstrained per-displacement taps of Eq.~\eqref{eq:supp-abl-conv}. DNO (w/o decay) deviates earlier in the opposite direction: the interface remains overly flat through step 67, which suppresses upward plume growth and leaves the mixing region confined to the lower half of the domain at step 90.

DNO-Fourier and DNO-attn are substantially less accurate. DNO-Fourier already develops oscillations along the interface by step 46, and its late-time fields become over-diffuse, with the mixing region spreading across most of the domain; its one-step error is $0.105$, more than three times that of DNO. DNO-attn degrades further: the field loses any coherent interfacial structure by step 46 and the rollout diverges before step 67, at a one-step error of $0.176$. Both variants replace the scalar coordinate-generated kernel with a more expressive spatial operator---channel mixing within the retained Fourier modes in one case and an input-dependent attention kernel in the other---and both perform markedly worse than the input-independent Toeplitz variants. This supports the architectural choice in the main text: under scarce training trajectories, the spatial stage is best restricted to a simple linear map, leaving nonlinear cross-channel interactions to the pointwise network that follows it.

\subsection{Extended visualization of axial kernels}
\label{sec:ablation-kernels}

\begin{figure}[!ht]
\centering
\includegraphics[width=\textwidth]{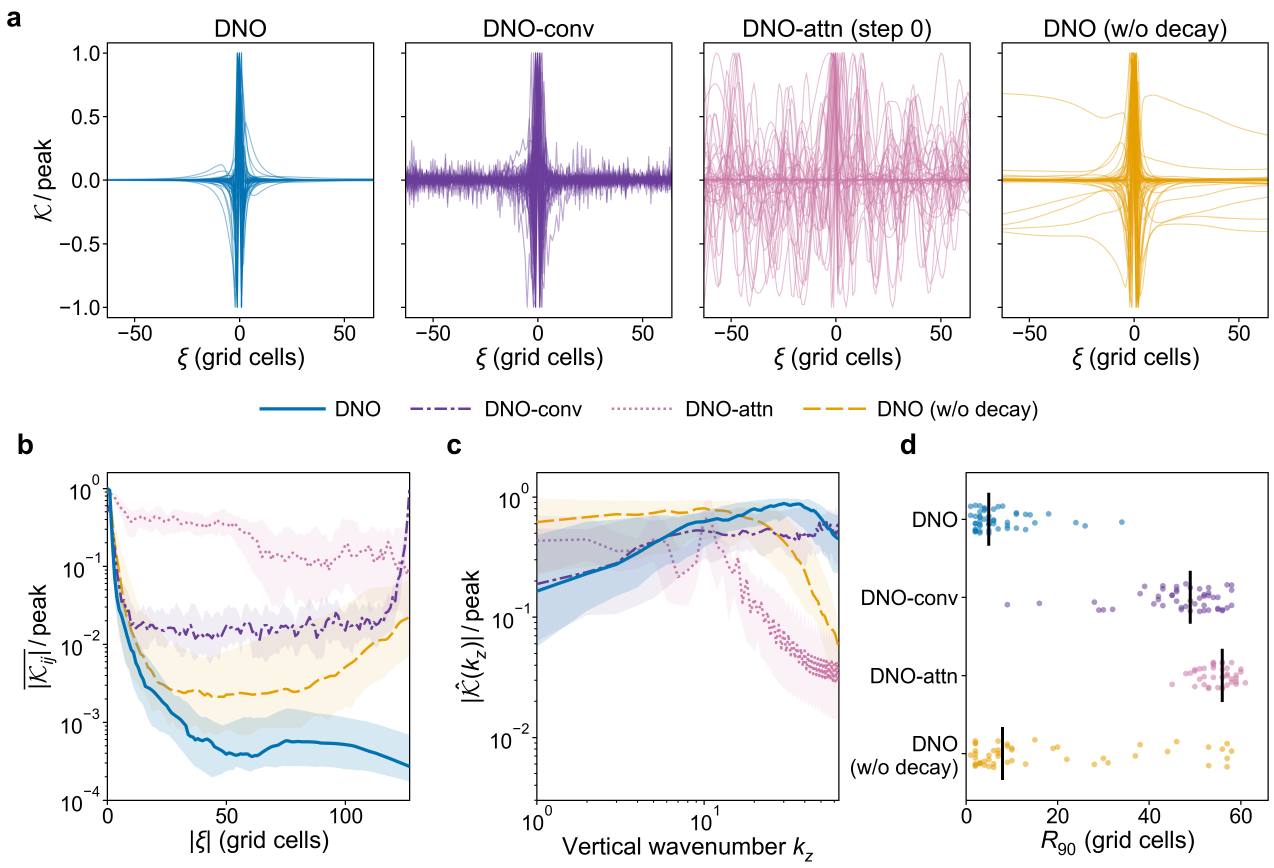}
\caption{\textbf{Extended visualization of the vertical axial kernels of the ablated models for Rayleigh--Taylor turbulence.}
This figure extends Fig.~6b--e of the main text by adding the input-dependent attention variant DNO-attn (evaluated at step~0 of the Traj.~3 rollout). Kernels are taken from the vertical axial matrices $K_{z,h}^{(l)}$ ($N_z=128$) of all layer--head pairs ($L=5, H=10$ for DNO, DNO-conv and DNO (w/o decay); $L=4, H=10$ for DNO-attn); $\xi$ is the displacement in grid cells.
\textbf{a},~Centre-row profiles $\mathcal{K}(\xi)$.
\textbf{b},~Mean $|\mathcal{K}_{ij}|$ over grid-point pairs at distance $|\xi|$.
\textbf{c},~Fourier spectrum of the centre-row profile.
\textbf{d},~Effective receptive-field radius $R_{90}$ containing $90\%$ of the cumulative absolute weight of the centre row; black bars are medians.
All curves are normalized by their peak; in \textbf{b} and \textbf{c}, lines are medians and bands interquartile ranges over layer--head pairs. DNO-Fourier is not shown because it parameterizes the axial operator in Fourier space and mixes channels within each head.}
\label{fig:s2}
\end{figure}

Fig.~6b--e of the main text analyses the static vertical kernels of DNO, DNO-conv and DNO (w/o decay). Fig.~\ref{fig:s2} extends those diagnostics to DNO-attn, whose kernel depends on the input state and is evaluated here at the initial snapshot (step~0) of the Traj.~3 rollout.

In contrast to the localized profiles of DNO, the DNO-attn centre-row profiles are highly disordered and oscillate with large amplitude across the entire vertical column (Fig.~\ref{fig:s2}a). Its distance-averaged kernel magnitude stays near $10^{-1}$ across all grid separations (Fig.~\ref{fig:s2}b), its vertical spectrum rolls off more steeply at high wavenumbers than that of DNO (Fig.~\ref{fig:s2}c), and every layer--head kernel has a broad receptive field, with a median $R_{90}$ of $56$ grid cells and all 40 kernels exceeding $40$ grid cells (Fig.~\ref{fig:s2}d). Taken together with the rollout divergence in Fig.~\ref{fig:s1}, these diagnostics indicate that a single training trajectory is insufficient to constrain the much larger space of input-dependent attention kernels.

\bibliographystyle{unsrt}
\bibliography{sn-bibliography}